\documentclass[manuscript,screen]{acmart}
\AtBeginDocument{%
  }

\setcopyright{acmlicensed}
\copyrightyear{2018}
\acmYear{2018}
\acmDOI{XXXXXXX.XXXXXXX}
\acmConference[Conference acronym 'XX]{}{}{}
\acmISBN{978-1-4503-XXXX-X/2018/06}

\usepackage{xspace}
\usepackage{multirow}
\usepackage{adjustbox}
\usepackage{pifont}
\usepackage{wasysym}
\usepackage[dvipsnames]{xcolor}
\usepackage{threeparttable}
\usepackage{placeins}
\usepackage{caption}
\usepackage{threeparttable}
\usepackage{booktabs}
\usepackage{adjustbox}

\newcommand{\Full}{\textcolor{Green}{\textbf{Full}}}
\newcommand{\Partial}{\textcolor{black}{Partial}}
\newcommand{\Missing}{\textcolor{black}{Missing}}

\newcommand{\palpha}{\ensuremath{\text{P}^3\!\alpha}\xspace}
\newcommand{\pbeta}{\ensuremath{\text{RP}^3\!\beta}\xspace}
\newcommand{\iALS}{iALS\xspace}

\newcommand{\EASER}{EASE$^R$\xspace}

\newcommand{\eg}{e.g.,\xspace}

\NewDocumentCommand{\resulttable}{o m m m o}{%
  \begin{table*}[!htbp]
    \caption{Performance comparison between baselines and #3 on the #4 dataset\IfValueT{#5}{ (#5)}.}%
    \label{tab:#3_results_\IfValueTF{#1}{#1}{#4}}%
    \centering
    \input{#2}%
  \end{table*}%
}

\NewDocumentCommand{\resulttabletune}{o m m m o}{%
  \begin{table*}[!htbp]
    \caption{Performance comparison of #3 on the validation set of the #4 dataset\IfValueT{#5}{ (#5)} under original paper-released hyperparameters and our re-tuned configurations.}%
    \label{tab:#3_results_\IfValueTF{#1}{#1}{#4}}%
    \centering
    \input{#2}%
  \end{table*}%
}

\begin{document}

\title[Keep Defeating Defaults]{Keep Defeating Defaults? An Update to a Worrying Analysis of Reproducibility and Progress in Recommender Systems}


\author{Michael Benigni}
\email{michael.benigni@polimi.it}
\orcid{0009-0002-2810-5800}
\affiliation{%
  \institution{Politecnico di Milano}
  \city{Milan}
  \country{Italy}
}

\author{Andrea Pisani}
\email{andrea.pisani@polimi.it}
\orcid{0009-0001-9736-522X}
\affiliation{%
  \institution{Politecnico di Milano}
  \city{Milan}
  \country{Italy}
}

\author{Matteo D'Agostino}
\email{matteo2.dagostino@mail.polimi.it}
\orcid{0009-0000-2680-5753}
\affiliation{%
  \institution{Politecnico di Milano}
  \city{Milan}
  \country{Italy}
}

\author{Paolo Cremonesi}
\email{paolo.cremonesi@polimi.it}
\orcid{0000-0002-1253-8081}
\affiliation{%
  \institution{Politecnico di Milano}
  \city{Milan}
  \country{Italy}
}

\author{Maurizio {Ferrari Dacrema}}
\email{maurizio.ferrari@polimi.it}
\orcid{0000-0001-7103-2788}
\affiliation{%
  \institution{Politecnico di Milano}
  \city{Milan}
  \country{Italy}
}

\author{Ditemar Jannach}
\email{dietmar.jannach@aau.at}
\orcid{0000-0002-4698-8507}
\affiliation{%
  \institution{University of Klagenfurt}
  \city{Klagenfurt}
  \country{Austria}
}

\renewcommand{\shortauthors}{M. Benigni et al.}

\begin{abstract} 
In 2019, an alarming reproducibility study of then-recent recommendation models identified major shortcomings in common research practices. Beyond limited reproducibility, the authors found that progress in the field was largely hampered by experimental designs in which newly proposed models were compared against weak or insufficiently tuned baselines. Half a decade later, we revisit these concerns to assess whether the community has adopted more rigorous methodological standards and whether claims of outperforming the state-of-the-art can be validated more reliably today. To this end, we attempted to reproduce the results of seven papers published at a premier venue for recommender systems research. We also refine the methodology of previous reproducibility studies through a three-way comparison of published measurements, results obtained from the original source code, and repeated executions of validated ported implementations. Combined with a reproducibility criterion based on relative error across repeated runs  and statistical significance testing, this approach enables a more detailed investigation of the potential causes of non-reproducibility and the empirical evidence supporting claimed improvements. 

Our findings are sobering. Reproducibility remains an unresolved challenge, with many results proving difficult to reproduce. More concerningly, the reported effectiveness gains largely disappear when the proposed methods are compared with properly tuned baseline methods from the literature: of the seven analyzed methods, only one approach reliably outperformed baselines in most, though not all, evaluated settings. These findings suggest that methodological weaknesses continue to persist in the field and highlight the need for greater rigor throughout the scientific process, including experimental design, research reporting, and peer review.

\end{abstract}



\maketitle

\section{Introduction}
\label{sec:introduction}

Building a real-world recommender system is a non-trivial problem that requires the consideration of multiple stakeholders' interests, the selection of appropriate user modeling and item ranking approaches, and the design of an effective user interface~\cite{JannachZanker2022}. In the scientific literature, the primary research focus is on the development of novel machine learning models for the item ranking task. In this context, the recommendation problem is typically abstracted as a machine learning task, where the objective is to learn the parameters of a function that predicts the relevance of previously unseen items for a given user profile~\cite{Adomavicius2005NextGenRS}.

Over the past three decades, countless machine learning approaches have been applied to this problem, ranging from early nearest-neighbor methods to matrix factorization, deep learning, and, more recently, techniques based on Large Language Models. As in many other areas of applied machine learning, research progress is typically assessed through data-driven (``offline'') experiments, where a newly proposed model is considered an advance if it outperforms previous approaches (the ``state-of-the-art'') on one or more offline evaluation metrics using established benchmark datasets.

Given the large number of new models proposed each year, many of which claim improvements over the state-of-the-art, researchers have long questioned whether all such claims can be justified. As early as 2013, \citet{Konstan2013Toward} argued that some methods may appear superior simply because they are compared against poorly tuned ``straw man'' baselines. Similar concerns about ``improvements that do not add up'' had been raised even earlier in the Information Retrieval literature~\cite{Armstrong2009Improvements}.

In 2019, when research was strongly driven by advances in deep learning techniques, \citet{Dacrema2019AreWeReally} asked whether the field was ``\emph{really making much progress}.'' Their findings were concerning: only 7 out of 18 analyzed deep learning models published in top-tier conferences were reproducible, and only a single model consistently outperformed a set of older, conceptually simpler, but properly tuned baselines. Since then, expectations regarding reproducibility have improved, and sharing code for newly proposed models has become common practice. However, as highlighted in~\cite{Shehzad2025WeShare}, sharing code for baseline implementations\footnote{As shown in~\cite{HidasiC23ThirdParty}, baseline implementations may also be incomplete or incorrect.} and providing detailed information about hyperparameter tuning for these baselines remain rare practices. Consequently, it is still often impossible to reproduce and verify the central claims of performance improvements over existing methods.

In this study, we revisit the question of reproducibility and empirical progress in recommender systems several years after the concerns raised by~\citet{Dacrema2019AreWeReally}. During this period, the community has become increasingly aware of these issues, and some venues have introduced initiatives aimed at improving reproducibility, \eg the Reproducibility Track at RecSys, introduced in 2020. Against this background, we focus on ACM KDD, one of the leading conferences in data mining and machine learning, where rigorous empirical validation should be a particularly important criterion for publication. While KDD has adopted general reproducibility guidelines and voluntary artifact-sharing measures, it does not have a dedicated reproducibility track comparable to that of RecSys. This makes it particularly relevant to examine whether longstanding methodological concerns remain present in papers accepted through its regular research track. For this purpose, we scanned the proceedings of ACM KDD~'24 for papers proposing new recommendation models. We then \emph{(a)} attempted to reproduce their reported findings using the artifacts shared by the authors and \emph{(b)} benchmarked the models against a set of simpler, properly tuned baselines, following the authors' original evaluation protocols.

Beyond updating the analysis of \citet{Dacrema2019AreWeReally}, our study refines the methodology of previous reproducibility studies in several ways. We first validate the correctness of ported implementations through deterministic comparisons with the original code. We then compare the results reported in the publications with those obtained by executing the original source code and our validated implementations across repeated runs. This three-way comparison allows us to better investigate the potential causes of reproducibility failures, distinguishing discrepancies already present when executing the released artifacts from those associated with corrections to experimental protocols or stochastic variability. Building on \citet{Dacrema2019AreWeReally} and \citet{Benigni2026Diffusion}, we also adopt a reproducibility criterion combining repeated executions with a fixed relative-error tolerance, and investigate its sensitivity to the chosen threshold. Finally, we complement benchmark comparisons with user-level statistical significance testing to assess whether the observed performance advantages are statistically supported.

Overall, our findings indicate progress in artifact sharing for the proposed models, as all papers provided runnable code. However, code for the baseline models was shared in only two cases. More concerningly, our performance comparison revealed that \emph{only one of the seven proposed models outperformed all traditional baselines in a majority of the evaluated settings under both mean effectiveness and statistical significance}. The remaining models either failed to surpass the baseline performance or, in some cases, achieved substantially lower performance than reported in the original papers.

Our results therefore provide further evidence that recommender systems research continues to be affected by \emph{phantom progress}~\cite{Dacrema2019AreWeReally}, whereby reported improvements may stem from comparisons against weak or insufficiently tuned baselines rather than genuine methodological advances. These findings underscore the sustained need for greater reproducibility, more rigorous baseline tuning, and stronger methodological standards in future research. Furthermore, our observations suggest that the research community may place disproportionate emphasis on technical novelty in terms of complex machine learning architectures and exhibit a ``hyperfocus'' on predictive accuracy~\cite{wagstaff2012machine}, while undervaluing methodological rigor.

\paragraph{Positioning}
Our work contributes to the growing literature on reproducibility and empirical reliability in recommender systems \cite{Dacrema2019AreWeReally,ferraridacrema2020tois,Benigni2026Diffusion,DBLP:journals/tois/DacremaBF26} in two ways. First, we revisit the concerns raised by \citet{Dacrema2019AreWeReally} in a recent cohort of KDD papers, including recommendation tasks beyond traditional collaborative filtering. Our findings demonstrate that longstanding methodological weaknesses persist even at a premier conference, despite years of increased awareness and discussion. Second, we extend previous reproducibility studies through an integrated methodology that enables a more detailed investigation of the likely causes of non-reproducibility and a more rigorous assessment of claimed performance improvements. Although seven papers may appear to be a limited sample, reproducing and thoroughly benchmarking each requires an experimental effort comparable to conducting the original study. Our analysis therefore entails the experimental workload of seven independent studies, making the same depth of investigation impractical at a substantially broader scale.

The remainder of this paper is organized as follows. Section~\ref{sec:methodology} describes our research methodology, Section~\ref{sec:results} presents an in-depth analysis of the individual papers, and Section~\ref{sec:discussion} discusses the implications of our findings and outlines directions for future work.

\section{Methodology}
\label{sec:methodology}

In this study, we build on the methodology established
by previous reproducibility studies
\cite{Dacrema2019AreWeReally,ferraridacrema2020tois,
Benigni2026Diffusion,DBLP:journals/tois/DacremaBF26}.
We begin by identifying a set of candidate papers by scanning the Research Track proceedings of ACM KDD~'24. The reason why we target KDD~'24 instead of a more recent one is that this type of reproducibility study is time-consuming and began before KDD~'25 took place. While the track contains 18 papers related to recommendation, we select only those that propose new recommendation models for tasks compatible with a top-$K$ recommendation setting, including standard collaborative filtering as well as tag-aware, multi-behavior, group, and bundle recommendation. We did not include methods that employ LLM embeddings for tasks different from the top-$K$ setting\footnote{We excluded one paper targeting a click-through-rate prediction task and another one focusing on sequential recommendation.}, methods for session-based or social recommendation, off-policy estimation, or methods that targeted specific domains such as \cite{DBLP:conf/kdd/0001TS0K24,DBLP:conf/kdd/JiangZWY024,DBLP:conf/kdd/LiangZQFS24,DBLP:conf/kdd/ZhangSXHWS024}. This process led us to identify 7 candidate papers. We then verified the availability of the source code and data artifacts provided by the original authors. If those were not publicly available, we contacted all authors by email.

For each candidate paper, we follow three stages. First, we assess whether the artifacts are \emph{complete} and runnable and, especially for the data splits, \emph{consistent} with the description provided in the paper. To pass this stage, the original artifacts should: \emph{i}) include the experimental pipeline and the proposed model in a \emph{runnable} state;\footnote{We corrected minor issues when present, such as missing dependencies or incomplete environment specifications.} \emph{ii}) include the original train--test split, whose number of users, items, and interactions should be consistent with those reported in the original paper\footnote{One common inconsistency we identify is the presence of duplicate interactions in the train--validation--test splits \cite{DBLP:conf/recsys/HidasiC23a}. In such cases, we modify the data split by removing the repeated interactions from the training and validation data, ensuring that train, validation and test sets do not intersect.} or use a publicly available dataset and provide sufficient information on the preprocessing to allow us to reproduce it.\footnote{We did not have access to all the datasets in two cases: RGCL~\cite{tang2024rgcl} where we received no reply from the authors, and CDR~\cite{guo2024cdr} where the authors replied but could not provide the original preprocessed data.} When we encountered issues, we contacted the authors by email. Out of the 7 candidate papers, we contacted the authors of 4 but received a response from only one.

Once the artifacts are deemed runnable and complete, we port the proposed methods into the evaluation framework used by \citet{Dacrema2019AreWeReally}, implementing the exact same evaluation protocols of the original papers to ensure consistent comparisons with our baselines. Before assessing reproducibility, we validate the porting process by comparing the outputs of the original and ported implementations on one dataset per method, under identical configurations and with sources of randomness eliminated. We verify that the outputs match exactly, establishing equivalence between the implementations under the validated conditions.

We then execute the original source code once, using the released datasets, hyperparameters, and experimental configurations, and independently execute each ported implementations five times. Together with the results reported in the original publications, this enables a three-way comparison between \emph{(i)} the published measurements, \emph{(ii)} the results obtained by executing the original source code, and \emph{(iii)} those produced by our ported implementations. This comparison helps identify the sources of non-reproducibility. If the original code fails to reproduce the published results, the discrepancies may reflect missing experimental information, unavailable configurations, or other limitations of the released artifacts. Conversely, if the original code reproduces the published measurements but the ported implementation does not, the deterministic validation allows us to focus on differences introduced by corrections to the experimental protocol, such as overlapping interactions in the released data splits, or on stochastic variability across independent executions.\footnote{When overlaps between training, validation, and test data were identified, we additionally used this comparison to assess the impact of correcting the released data splits.} This procedure therefore allows us to move beyond determining whether reported measurements are reproducible and to investigate the methodological factors responsible for discrepancies. Reproducibility papers methodology usually do not enable this causal attribution of non-reproducibility.

We then begin the reproduction attempt by running the experiments according to the methodology described in the original papers, for example, by using the same evaluation metrics and cutoffs and the same policy regarding the removal of items already seen by the user. We identify three instances (SGFCF~\cite{peng2024sgfcf}, SCCF~\cite{wu2024sccf}, DCF~\cite{he2024dcf}) where the adopted protocol is not entirely consistent with the task and common practice in existing research. Instead of removing duplicate user-item interactions before creating the train--validation--test splits, as commonly done in top-$K$ recommendation scenarios\footnote{Retaining duplicate user-item interactions is common in different recommendation scenarios like sequential or session-based recommendation tasks.}, the authors remove repeated recommendations only during testing. This inconsistency with the top-$K$ recommendation task may also introduce some sort of data leakage; \eg the same interaction could be present both in the validation and test sets.

According to the definition of the ACM Policy on Artifact and Review Badging\footnote{\url{https://www.acm.org/publications/policies/artifact-review-and-badging-current}}, reproducibility is defined as a different team being able to obtain the \emph{same results} by using the original authors' artifacts. However, defining what \emph{same results} means is not trivial \cite{DBLP:journals/ipm/MaistroBSF23}, and different strategies have been adopted, from a relative difference below $2\%$ \cite{DBLP:journals/tois/DacremaBF26} to requiring the results reported in the original paper to lie within one standard deviation of the mean obtained from repeated executions \cite{Benigni2026Diffusion}.

Building on the relative-error criterion of \citet{Dacrema2019AreWeReally} and the repeated-execution protocol of \citet{Benigni2026Diffusion}, we assess reproducibility using five independent runs. Let \(r>0\) denote a metric value reported in the original paper and \(x_i\) the corresponding value obtained in run \(i\). We define the mean absolute relative error as
\[
\operatorname{MARE}
=\frac{1}{R}\sum_{i=1}^{R}\frac{|x_i-r|}{r}
\]
with $R$ denoting the number of repetitions. A measurement is considered successfully reproduced when \(\operatorname{MARE}\leq 0.02\). By computing the absolute deviation separately for each run before averaging, this criterion prevents deviations above and below the reported value from cancelling. It therefore evaluates agreement with the reported value across individual executions. We apply this criterion to the five executions of the ported implementation, using the published measurement as reference, while the results obtained from the original code serve to interpret the possible causes of any observed discrepancies.

Unlike a criterion based on standard deviation, this approach does not penalize nearly deterministic methods for exhibiting very low variability, nor does it tolerate larger discrepancies simply because a method is highly variable \cite{Benigni2026Diffusion}. Although across-run variability does not directly enter our reproducibility criterion, we use it to distinguish between cases where non-reproducibility may be due to high variability and cases where it may reflect systematic factors, such as differences in datasets, hyperparameter configurations, or other insufficiently documented experimental details.

Since the choice of a 2\% threshold is necessarily pragmatic, we additionally examine the sensitivity of the reproducibility assessment to alternative tolerances in Section~\ref{subsec:threshold_sensitivity}.

The final step in our analysis is to assess whether the original paper's claim that the proposed method \emph{outperforms the state-of-the-art} is supported. While one might expect this to be the case for a paper accepted at a top-level conference, multiple studies have shown that common research practices, such as fixing the embedding size to an arbitrary value, using \emph{default} hyperparameters for baselines, or including only recent and complex models \cite{ShehzadJ23, ferraridacrema2020tois, Benigni2026Diffusion, DBLP:journals/tois/DacremaBF26}, can easily produce comparisons in which no baseline actually represents the state-of-the-art and may instead perform far below it\footnote{See for example in \cite{DBLP:journals/tois/DacremaBF26} it was observed that for the commonly used Amazon-Book dataset, the newly proposed models based on Message Passing were substantially below a set of simple, older but well-optimized baselines.}. Hence, what actually represents the state-of-the-art for a given task and dataset is far less obvious than one might expect \cite{DBLP:conf/um/AnelliBNJP22,ShehzadJ23,DBLP:journals/corr/abs-1905-01395}. For this reason, since the candidate papers claim improvements over the state-of-the-art, we compare the results reported in the original papers, and the results obtained by our re-execution of the experiments with the available artifacts, against a set of 13 conceptually simple, yet well-optimized baselines, from different families of methods: non-personalized (Random, TopPop and Global Effects\footnote{A non-personalized method where the item score is the average of all ratings it has received. Scores of items with low support are penalized.}); nearest-neighbors models (User KNN~\cite{bell2007improved}, Item KNN~\cite{DBLP:conf/www/SarwarKKR01}) which use cosine similarity and shrinkage~\cite{bell2007improved}; graph-based models (\palpha, \pbeta~\cite{DBLP:journals/tiis/PaudelCNB17}, GF-CF~\cite{DBLP:conf/cikm/ShenWZSZLL21}); linear models (SLIM~\cite{DBLP:conf/icdm/NingK11}, \EASER~\cite{DBLP:conf/www/Steck19}); matrix factorization (PureSVD~\cite{DBLP:conf/recsys/CremonesiKT10}, \iALS~\cite{DBLP:conf/icdm/HuKV08}); and autoencoders (MultVAE~\cite{DBLP:conf/www/LiangKHJ18}).

We select the hyperparameters of all baselines via a Bayesian search from Scikit-Optimize. We explore a total of 50 hyperparameter configurations, with the first 30\% sampled at random as initialization points. We select the hyperparameter configuration that achieves the best recommendation quality on the validation data and then evaluate the model on the test data according to the original papers' experimental protocol. We use the same hyperparameter ranges and distributions as \cite{ferraridacrema2020tois,DBLP:journals/tois/DacremaBF26} as well as the same early-stopping strategy for methods based on iterative training.

To assess whether the observed performance differences are statistically significant, we perform paired, one-sided Wilcoxon signed-rank tests at the user level. For each evaluation metric considered in the original papers, we first average the proposed method's per-user scores across five independent runs and compute the paired differences with each available baseline. We consider two complementary hypotheses. First, we assess whether the proposed method significantly outperforms \emph{all} baselines, requiring the one-sided test against every baseline to yield $p < 0.05$. Second, we assess whether \emph{at least one} baseline significantly outperforms the proposed method. For this second hypothesis, we apply the Holm correction across baseline comparisons to control the family-wise error rate at $0.05$. For each evaluation metric, we report the largest one-sided $p$-value for the first hypothesis and the smallest Holm-adjusted $p$-value for the second.

Importantly, the outcomes of these statistical tests need not coincide with comparisons based solely on average recommendation metrics. A method may achieve a substantially higher average metric value than a baseline without significantly outperforming it, for example when the observed improvement is driven by large gains for a relatively small subset of users. Conversely, a modest average improvement may be statistically significant if the proposed method consistently outperforms the baseline across users. This difference arises because the Wilcoxon signed-rank test considers the paired distribution of per-user performance differences rather than only the difference between their averages. We therefore interpret average effectiveness and statistical significance as complementary evidence, and do not consider a non-significant difference as evidence of equivalence.

\section{Results}
\label{sec:results}

In this section we present the results of our analysis. First, we provide a summary of the main findings in Section \ref{subsec:summary} and then a detailed discussion for each paper in Section \ref{subsec:detailed-analysis}. Our experiments required training approximately 484 models (12,587 including all hyperparameter optimization runs). For space reasons, we report their results in Appendix \ref{app:complete-results}. We share the complete source code to reproduce all experiments\footnote{\url{https://anonymous.4open.science/r/repro-kdd-24/}}.

\subsection{Summary of Findings}
\label{subsec:summary}

\paragraph{Artifacts}
Table~\ref{tab:artifacts} summarizes the reproducibility artifacts released by the seven analyzed methods: SGFCF \cite{peng2024sgfcf}, BoxGNN \cite{lin2024boxgnn}, SCCF \cite{wu2024sccf}, RGCL \cite{tang2024rgcl}, POGCN \cite{zhang2024pogcn}, CDR \cite{guo2024cdr}, and DCF \cite{he2024dcf}. Overall, artifact availability is encouraging, consistent with previous studies \cite{Benigni2026Diffusion,Shehzad2025WeShare,DBLP:journals/tois/DacremaBF26}: all papers release the proposed method implementation, and six out of seven also provide either the original train--validation--test splits or the code and data needed to generate them. This trend is consistent with reproducibility guidelines \cite{Konstan2013Toward}, which recommend releasing source code, data splits, preprocessing scripts, hyperparameter configurations, random seeds, and execution instructions. These artifacts substantially facilitate independent reproduction and reflect the growing community awareness of reproducibility.

However, source code and data splits are often insufficient to reproduce the proposed method results, since key experimental details, especially hyperparameter configurations, are frequently missing or partially documented. As shown in Table~\ref{tab:artifacts}, only three papers (SGFCF, BoxGNN, and SCCF) provide complete hyperparameter configurations for all evaluated datasets and sufficient instructions for \emph{attempting} to reproduce the proposed method. The remaining works provide only partial hyperparameter configurations, requiring researchers to infer missing values.

Attempting to reproduce the baseline experiments of the original paper would be even more challenging. Although our study does not attempt this, Table~\ref{tab:artifacts} shows that baseline code is released only by BoxGNN and SCCF. Moreover, third-party baseline implementations may be incomplete or incorrect and can therefore substantially underestimate baseline effectiveness \cite{HidasiC23ThirdParty}.
None of the analyzed papers documents its baseline hyperparameter optimization protocol in enough detail to assess methodological fairness, for example by verifying that comparable search budgets were used \cite{DBLP:conf/iclr/MelisDB18,DBLP:journals/sac/McLatchieV24,ShehzadJ23}.

\begin{table}[!ht]
\caption{Summary of the artifacts released by the papers.}
\label{tab:artifacts}
\begin{adjustbox}{max width=\linewidth}
\begin{threeparttable}
\begin{tabular}{l|ccccccc}
\toprule
\textbf{} &
\textbf{SGFCF} &
\textbf{BoxGNN} &
\textbf{SCCF} &
\textbf{RGCL} &
\textbf{POGCN} &
\textbf{CDR} &
\textbf{DCF} \\
\textbf{} &
\cite{peng2024sgfcf} &
\cite{lin2024boxgnn} &
\cite{wu2024sccf} &
\cite{tang2024rgcl} &
\cite{zhang2024pogcn} &
\cite{guo2024cdr} &
\cite{he2024dcf} \\
\midrule
\textbf{Method code} & \Full & \Full & \Full & \Full & \Full & \Full & \Full \\
\textbf{Data splits} & \Full & \Full & \Full & \Missing & \Full & \Partial & \Full \\
\textbf{Method hparams} & \Full & \Full & \Full & \Partial & \Partial & \Partial & \Partial \\
\textbf{Baseline code} & \Missing & \Full & \Full & \Missing & \Missing & \Missing & \Missing \\
\textbf{Baseline hparams} & \Missing & \Missing & \Missing & \Missing & \Missing & \Missing & \Missing \\
\bottomrule
\end{tabular}

\end{threeparttable}
\end{adjustbox}
\end{table}

\paragraph{Reproducibility} The limitations of the released artifacts are reflected in the reproducibility outcomes summarized in Table~\ref{tab:summary_results}. The proportion of successfully reproduced measurements varies substantially across the analyzed methods, ranging from 62.5\% for SGFCF to 0\% for several other papers. Notably, the methods for which we achieve some level of reproducibility also provide both the original data splits and the complete hyperparameter configurations used in the published experiments (SGFCF, BoxGNN). This observation suggests that complete data splits and hyperparameter configurations are important prerequisites for reproducibility, although they are not sufficient by themselves. Indeed, the cases in which we were unable to reproduce the reported measurements can be traced back to three recurring causes. First, incomplete hyperparameter configurations frequently prevent an exact recovery of the experimental settings adopted in the original paper. 
Second, even with complete artifacts and hyperparameter configurations, we identify methodological issues in some of the original data preprocessing pipelines, particularly incorrect dataset splits \cite{DBLP:conf/recsys/HidasiC23a}, that directly affect the reported results. Third, some methods exhibit considerable variability across different executions, indicating that the effectiveness reported from a single run may not be representative of the expected effectiveness of the algorithm. This phenomenon is particularly evident for some datasets used by BoxGNN, CDR, POGCN and DCF. While part of this variability may be intrinsic to the method, we also observe that it can be amplified by implementation choices in the evaluation procedure. For example, we observe that sometimes CDR and POGCN produce ties on the scores of different items. Non-deterministic tie-breaking policies during ranking introduce an additional source of randomness that contributes to fluctuations in the reported effectiveness \cite{DBLP:conf/ecir/McSherryN08,DBLP:journals/tois/WebberMZ10}. 
The three-way comparison helps distinguish these different situations: for SGFCF, discrepancies arise primarily after correcting the original evaluation protocol, whereas for RGCL and POGCN, substantial discrepancies are already observed when executing the original source code. BoxGNN instead illustrates how stochastic variability can affect agreement with results reported from a single execution.

\begin{table}[!ht]
\centering
\caption{Summary of reproducibility and benchmark outcomes.
``Measurements'' counts the metric values included in our analysis.
All percentages use this count as their denominator.
``Reproducibility'' is the percentage reproduced;
``Best (paper)'' and ``Best (ours)'' are benchmark win rates
using reported and reproduced values, respectively. The significance-based rates indicate the percentage of measurements in which the proposed method
significantly outperforms all baselines, or is significantly
outperformed by at least one baseline, respectively
($\alpha=0.05$).}
\label{tab:summary_results}

\begin{minipage}{\linewidth}
\centering

\begin{adjustbox}{max width=\linewidth}
\begin{tabular}{l|ccccccc}
\toprule
&
\textbf{SGFCF}\textsuperscript{a} &
\textbf{BoxGNN} &
\textbf{SCCF} &
\textbf{RGCL} &
\textbf{POGCN} &
\textbf{CDR} &
\textbf{DCF}
\\

&
\cite{peng2024sgfcf} &
\cite{lin2024boxgnn} &
\cite{wu2024sccf} &
\cite{tang2024rgcl} &
\cite{zhang2024pogcn} &
\cite{guo2024cdr} &
\cite{he2024dcf}
\\

\midrule

\textbf{Measurements}
& 16 & 12 & 24 & 6 & 22 & 12 & 48 \\

\textbf{Available Test Datasets}
& 8
& 3
& 4
& 1\textsuperscript{b}
& 11\textsuperscript{c}
& 2\textsuperscript{d}
& 3 \\

\textbf{Backbones}
& - & - & - & - & - & - & 4 \\

\midrule

\textbf{Reproducibility}
& 62.5\%
& 41.7\%
& 33.3\%
& 0.0\%
& 0.0\%
& 0.0\%
& 14.6\% \\

\midrule

\textbf{Benchmark} & & & & & & \\

- Best (paper)
& 62.5\%
& 58.3\%
& 20.8\%
& 0.0\%
& 4.5\%
& 33.3\%
& 4.2\% \\

- Best (ours)
& 75.0\%
& 58.3\%
& 8.3\%
& 0.0\%
& 0.0\%
& 0.0\%
& 0.0\% \\

\midrule
\textbf{Benchmark with Significance} & & & & & & & \\

- Significantly Best (ours) \textsuperscript{e}
& 81.3\%
& 50.0\%
& 25.0\%
& 0.0\%
& 0.0\%
& 0.0\%
& 2.1\% \\

- Significantly Behind (ours)
& 0.0\%
& 33.3\%
& 62.5\%
& 100.0\%
& 72.7\%
& 83.3\%
& 81.3\% \\

\bottomrule
\end{tabular}
\end{adjustbox}


\vspace{3pt}

\par
\raggedright
\footnotesize
\setlength{\parindent}{0pt}
\setlength{\parskip}{1pt}

\textsuperscript{a} The original SGFCF implementation
evaluates @10 metrics at cutoff 11 due to an off-by-one error.
We report results with correct cutoff of 10 (see Appendix~\ref{app:sgfcf}).\par

\textsuperscript{b} RGCL reports results for 5 datasets,
but we could execute experiments for only 1.\par

\textsuperscript{c} POGCN reports results for 3 datasets:
one with 3 behaviors and two with 4 behaviors,
for a total of 11 behavior-specific test datasets.\par

\textsuperscript{d} CDR reports results for 3 datasets,
but we could execute experiments for only 2.\par

\textsuperscript{e} ``Significantly Best (ours)'' may exceed ``Best (ours)'' because the paired Wilcoxon test considers the distribution of per-user performance differences rather than only their average.

\end{minipage}
\end{table}

\paragraph{Benchmark} However, numerical reproducibility is only one dimension of our analysis. Recovering the metric values reported in the original papers does not necessarily validate the corresponding scientific claims, particularly when baseline optimization and evaluation settings are insufficiently documented. None of the analyzed papers release the complete hyperparameter optimization protocol for the baseline methods, making it impossible to verify whether comparisons were conducted under a fair and consistent tuning budget. Since recommender system effectiveness is highly sensitive to hyperparameter optimization, fixed or undocumented configurations may substantially distort model comparisons \cite{ShehzadJ23}. Moreover, baseline selection varies considerably across papers and is often weakly justified, increasing the risk of weak baseline propagation \cite{Dacrema2019AreWeReally}. We therefore complement our reproducibility analysis with the benchmark experiments described in Section~\ref{sec:methodology}.

With the exception of \citet{he2024dcf}, all analyzed papers claim state-of-the-art effectiveness across every reported setting. Table~\ref{tab:summary_results} reports instead the percentage of measurements in which each method outperforms our tuned baselines, using both our re-executions and the original reported values. The conclusions are markedly different: none of the seven methods consistently outperforms the baselines, even using the original reported results, while four almost never outperform them in our re-execution. Only SGFCF largely preserves its reported advantage, outperforming our baselines in 75\% of the settings in our re-executions, whereas BoxGNN remains competitive in only about half of the settings.

Statistical significance testing further supports these
findings. SGFCF is the only method that significantly
outperforms all baselines in the majority of measurements
(81.3\%), followed by BoxGNN (50.0\%), while the remaining
methods rarely or never achieve statistically significant
superiority. Conversely, for most methods, at least one
baseline significantly outperforms the proposed approach
in a substantial proportion of measurements.
Since multiple measurements may be derived from the same dataset and are therefore potentially correlated, the reported percentages should be interpreted as descriptive summaries of the evaluated settings rather than independent statistical evidence of overall superiority.

This finding is particularly striking for methods targeting specialized recommendation settings, such as multi-behavior, item-bundle, and group recommendation. Their reported advantages largely vanish when compared against carefully tuned generic top-$k$ recommendation baselines under a consistent evaluation and tuning protocol. This does not imply that these methods are ineffective; rather, it indicates that the empirical evidence provided in the original publications is often insufficient to support their reported claims.

\subsection{Detailed Analysis}
\label{subsec:detailed-analysis}
\subsubsection{\textbf{SGFCF}}
\label{subsubsec:sgfcf}
\citet{peng2024sgfcf} propose SGFCF, a graph-filtering method for collaborative filtering. The method combines a graph normalization, designed to better separate noisy components of the frequency spectrum across different density regimes, with a novel closed-form graph filter intended to provide high expressive power.

\paragraph{Artifacts}
The released artifacts are largely complete and usable. The source code is executable, and the released repository provides train/test splits for the four datasets and both density settings reported in the paper, obtained with two split ratios: 80/20 for the ``dense'' setting and 20/80 for the ``sparse'' setting. Although the paper mentions a validation set, the released data contain only train--test splits.\footnote{Since the statistics of the released splits match those reported in the paper, the validation interactions were likely merged back into the released training data.} We therefore split the released training data into internal training and validation sets to optimize our baselines; after hyperparameter selection, each baseline was retrained on the full released training set, consistently with the original SGFCF protocol. The final comparison is based on ranking candidate items after removing those already observed in training. We also found overlapping interactions in some train--test splits, especially Pinterest and Yelp, which we removed to make the evaluation consistent with the task described in the paper. The baseline tuning protocol used in the original paper is only minimally described, making it difficult to assess whether SGFCF was compared with the original baselines under equally optimized conditions. The reported metrics are Recall and NDCG at cutoff 10.\footnote{The original SGFCF implementation has an off-by-one error, with @10 effectively evaluated at cutoff 11. We report corrected @10 results; see Appendix \ref{app:sgfcf} for details.}

\paragraph{Reproducibility} The complete SGFCF results are reported in Appendix~\ref{app:sgfcf}; here we summarize the main reproducibility outcomes. The original implementation reproduces the reported SGFCF results exactly when run on the released artifacts. In our framework, SGFCF is also reproducible in most dataset-density combinations, with negligible variability across the five runs, as expected from an almost deterministic closed-form method. The few discrepancies are systematic rather than stochastic and occur mainly in datasets whose released splits contain more overlapping interactions. Therefore, these discrepancies should not be interpreted as instability of SGFCF, but rather as a consequence of inconsistencies in the released data splits and evaluation protocol.

\paragraph{Benchmark} The comparison with our optimized baselines confirms that SGFCF is a very strong method. In most settings it is the best-performing algorithm, and when it is not, it remains highly competitive. On CiteULike with the ``dense'' split, EASE-R slightly outperforms SGFCF, while on Pinterest with the ``dense'' split MultVAE is slightly better; however, the differences are small and SGFCF remains among the strongest methods. On the ``sparse'' settings, where graph filtering methods are usually less effective, SGFCF is particularly competitive and often outperforms both classical collaborative baselines and neural methods. To investigate whether SGFCF's released hyperparameters are consistent with validation-based model selection, despite the original validation splits not being released, we perform an additional hyperparameter search using our internal validation splits in Appendix~\ref{app:sgfcf_tuning}. The resulting configurations are typically $5$--$15\%$ weaker than the released ones, but SGFCF remains among the strongest methods in most settings.

\paragraph{Summary} Overall, our results substantially support the main empirical claim of the paper: SGFCF is a stable, efficient, and highly competitive graph-filtering approach in most evaluated settings, especially on the ``sparse'' data splits. This conclusion is further supported by the statistical significance analysis, which shows that SGFCF significantly outperforms all baselines in 81.3\% of the evaluated measurements.

\subsubsection{\textbf{BoxGNN}}
\label{subsubsec:boxgnn}
\citet{lin2024boxgnn} propose BoxGNN, a tag-aware recommendation model that embeds users, items, and tags as boxes in a shared multi-dimensional space. The model builds a collaborative tag graph and performs message passing through box-level union and intersection operations, with a volume objective used to score user--item intersections.

\paragraph{Artifacts} The released artifacts are complete and runnable: they include source code, the original train--validation--test splits for the three datasets used, and preprocessing code for the collaborative tag graphs. The experimental protocol uses an $80/10/10$ random split of tag assignments, evaluates Recall and NDCG at cutoffs 10 and 20
, and constructs the tag graph only from training data. 
The paper reports only the results of a single run and only partially specifies hyperparameter tuning: the optimized metric is not stated, although the code indicates Recall@10 is used for early stopping. Moreover, baseline tuning is barely described, and the baseline comparison in the original paper mostly considers very recent models (all except MF-BPR \cite{DBLP:conf/uai/RendleFGS09}), mostly based on graph convolutional networks. Also the problem of fixed hyperparameters \cite{DBLP:conf/sigir/ShehzadDJ25} is present, as the embedding dimension and the batch size are kept fixed across the baselines.

\paragraph{Reproducibility} The complete BoxGNN results are reported in Appendix~\ref{app:boxgnn}. The original implementation produces results close to those reported in the paper when using the released seed, but the model shows non-negligible variability across seeds. Under our 2\% mean absolute relative error criterion, all four measurements are successfully reproduced on E-Shop. 
On LastFM, only Recall@20 satisfies the criterion, while none of the four measurements satisfies it on MovieLens, although the means remain close to the values in the paper, e.g., our mean Recall@10 estimate is 2.25\% higher than the original results. This suggests that the artifacts are reliable but that reporting a single run is insufficient: depending on the random seed, individual runs may either closely match or differ non-negligibly from the reported values.

\paragraph{Benchmark} The results of our comparison with the optimized baselines are not consistent with the original claims on some datasets. On MovieLens, BoxGNN remains the best method when compared to our baselines, both using the metrics reported in the paper and the means we obtained. On LastFM, BoxGNN is competitive but not uniformly best: MultVAE slightly outperforms both the original and our BoxGNN on Recall@10. On E-Shop, the claim of state-of-the-art effectiveness is not supported. Several optimized baselines outperform BoxGNN by a large margin; for example, SLIM obtains a Recall@10 value 16\% higher than our BoxGNN result and 15\% higher than the value in the original paper. 

\paragraph{Summary} Overall, the BoxGNN artifacts are usable, and the reported results are reproducible only when the variability on the evaluated dataset is limited. Moreover, the method remains competitive across datasets, but its advantage over strong state-of-the-art baselines does not hold on the E-Shop dataset. However, this comparison should be interpreted in light of the fact that our baselines are not specifically designed to exploit tag information, whereas BoxGNN leverages this additional signal. The significance analysis confirms this mixed outcome, with BoxGNN significantly outperforming all baselines in 50.0\% of measurements, while at least one baseline achieves significantly better performance in 33.3\%.

\subsubsection{\textbf{SCCF}}
\citet{wu2024sccf} propose SCCF, a simple contrastive collaborative filtering method. The paper connects contrastive learning with graph convolution and exploits this link to remove explicit graph convolutional layers: users and items are modeled with naive embeddings and optimized through a contrastive objective.

\paragraph{Artifacts} The released artifacts are mostly usable. The source code is executable and the four datasets used in the experiments described in the paper are provided before splitting, while the train--validation--test split is generated through RecBole \cite{recbole1, recbole2} using an $80/10/10$ per-user holdout. The original fixed splits are not released, but the splitting procedure is reproducible. Dataset statistics are mostly consistent with the paper, except for minor discrepancies. However, some duplicated interactions are found in the Pinterest split, even if the split was performed by RecBole, which indicates how important it is to verify one's artifacts thoroughly.\footnote{It should also be noted how issues with RecBole have been shared in other studies \cite{DBLP:conf/recsys/PetrovM22a,DBLP:journals/access/BetelloPSTBTS25} which indicates that caution is in order even when using popular libraries.} Hyperparameter optimization is only partially specified. The paper reports the selected values but neither the complete search space nor the baseline tuning protocol. The final model, according to the original evaluation, is trained only on the training set but validation interactions are still removed as if they were seen items, even though they were not. The metrics reported in the paper are Recall and NDCG at 10, 20 and 50.

\paragraph{Reproducibility} The complete SCCF results are reported in Appendix~\ref{app:sccf}. The original implementation closely matches the reported results on most datasets, although a larger gap is observed on Yelp. In our framework, SCCF is fully reproducible on Beauty and partially reproducible on Gowalla, with very limited variability across seeds. For instance, on Beauty the Recall@20 is reproduced, as it differs only by 0.5\% compared with the values reported in the paper. On Yelp and Pinterest, however, the results we obtain are systematically lower. For Pinterest, given the very low across-run variability, this discrepancy is likely partly explained by the overlapping interactions. After removing them, Recall@20 decreases by 13.6\% from the reported  value. For Yelp and for the non-reproduced metrics on Gowalla, the discrepancy likely reflects missing experimental details, and the original source code confirms our results.

\paragraph{Benchmark} The comparison with our optimized baselines yields results inconsistent with the original paper. SCCF remains highly competitive, especially on Beauty and Pinterest when using the original reported results. However, it is not consistently the best method once classical collaborative baselines are included. On Beauty, MultVAE and SLIM slightly outperform SCCF on some metrics, although the differences are small. On Gowalla, SLIM is substantially stronger than SCCF in both our runs and the original results, e.g., Recall@20 is 13\% higher than ours and 11\% higher than the one reported in the paper. On Yelp, MultVAE outperforms SCCF according to both our results and the values reported in the paper. 

\paragraph{Summary} On balance, SCCF can be considered an effective method, although the claim of consistent superiority over the state-of-the-art is not fully supported. Indeed, statistical significance testing reveals that SCCF significantly outperforms all baselines in only 25.0\% of measurements, while at least one baseline significantly outperforms it in 62.5\%.

\subsubsection{\textbf{RGCL}}
\citet{tang2024rgcl} propose RGCL, a graph contrastive learning method built on LightGCN. The method generates contrastive views based on the decision boundary and optimizes an adversarial contrastive loss based on user and item relations.

\paragraph{Artifacts} The artifacts are incomplete. While the source code is executable, the authors release none of the five datasets reported in the paper, nor their original train--validation--test splits. The authors provide preprocessing and splitting notebooks for most datasets, but not for Kuaishou, and the exact dataset versions or download links are not specified. We could reproduce only the 80/10/10 MovieLens-1M splits.\footnote{We applied the preprocessing and splitting code to the data downloaded from \url{https://grouplens.org/datasets/movielens/1m/}, even if no link is provided by the original paper i.e., the authors may have split an already preprocessed version of the dataset. All statistics match the released preprocessing logs, except for the number of items. We asked the authors for the other preprocessed datasets but we received no reply.} The paper reports the hyperparameter search space through the project page, but does not provide the optimal hyperparameters used for the reported results, nor the tuning protocol for the baselines. The reported metrics are Recall and NDCG at cutoffs 10, 20 and 50.

\paragraph{Reproducibility} The complete RGCL results are reported in Appendix~\ref{app:rgcl}. Due to the absence of the optimal hyperparameters and original data splits, our evaluation was limited to MovieLens-1M with the available default hyperparameters. The ported implementation matches the original implementation under this setting, suggesting that the porting is correct. However, both implementations obtain results far below those reported in the paper, indicating that the discrepancy is caused by missing experimental details and artifacts. For example, both the original code and our ported version produce an 87\% lower Recall@20. The variability across seeds is small, suggesting that the issue is the lack of experimental details, like the unavailable optimal hyperparameters and incomplete data artifacts. Consequently, the reported RGCL results cannot be considered reproducible from the released artifacts alone.

\paragraph{Benchmark} Given these limitations, the comparison of RGCL with our baselines should be interpreted with caution. Our benchmark is meant to assess whether the reported superiority claims hold under a transparent and consistent evaluation protocol, but this requires first being able to obtain the correct hyperparameter configuration and data splits. Since the default hyperparameter configuration we have for RGCL cannot be used to meaningfully assess its effectiveness, we instead conduct a more qualitative analysis comparing the values reported in the paper with our optimized baselines on MovieLens-1M: EASE-R obtains superior Recall@20 of 4.7\%, and higher NDCG@20 of 8.2\%, compared to the RGCL values in the paper. 

\paragraph{Summary} Overall, the lack of sufficient experimental details and artifacts prevents us from verifying the reported results and reliably assessing RGCL’s claimed superiority over the state of the art. In our experiments with the available configuration, at least one baseline significantly outperforms RGCL in every evaluated measurement.

\subsubsection{\textbf{POGCN}}
\citet{zhang2024pogcn} propose POGCN for multi-behavior collaborative filtering. The method builds a single weighted graph from behavior combinations, using a partial order such as click $\leq$ cart $\leq$ buy, and applies LightGCN-like propagation to learn one embedding per user and item. Training uses partial-order BPR, sampling behavior combinations based on their rank and frequency.

\paragraph{Artifacts} The artifacts are incomplete. The code is publicly available and executable, and the datasets are provided, but the original train--validation--test split is released only for one dataset out of three (Taobao). For the other two (Beibei and Tenrec), the repository includes the preprocessed data and splitting code but no fixed random seed, preventing exact reproduction of the authors' splits. Nevertheless, we generated new 80/10/10 splits using the released preprocessing and splitting procedure. We found overlapping interactions in our training-test split of Tenrec obtained with the shared splitting code, and the data preprocessing criterion seems inconsistent with that described in the paper. 
Hyperparameter information is incomplete as well: the search space is only partially reported, and optimal values are provided only for Taobao. We therefore used the Taobao configuration for Beibei and Tenrec. Finally, the protocol evaluates Recall@20 and NDCG@20 for each behavior, selecting the best epoch by Recall@20 on the target behavior.

\paragraph{Reproducibility} The complete POGCN results are reported in Appendix~\ref{app:pogcn}. The original implementation does not reproduce the reported results, despite the paper stating that results are averaged over five seeds. Discrepancies are systematic in both directions. Focusing on Recall@20, on Beibei-buy the original code is approximately \(8.5\%\) lower than the paper value, while our ported implementation remains in the same range as the original code. Conversely, on Tenrec-share, the original code result is about \(51\%\) higher than the paper value; our mean is close to the original implementation, but shows non-negligible variability, with a relative standard deviation of about \(10\%\), and remains \(45.4\%\) higher than the paper value. We attribute this instability mainly to the small target-behavior test sets and to the many tied item scores, since stochastic training differences and nondeterministic tie-breaking can substantially affect the final rankings. Since the ported implementation matches the original code under the same seed and deterministic tie-breaking, the remaining discrepancies are likely due to missing hyperparameter details and unreleased original splits.

\paragraph{Benchmark} The comparison with our optimized baselines does not support the original state-of-the-art claims. This is especially notable because POGCN is designed for multi-behavior recommendation, while our baselines are behavior-agnostic and ignore behavior labels. Despite this disadvantage, several simple baselines outperform POGCN on most behavior-specific tasks, both with our reproduced values and, often, with the original paper values. On Taobao, \(\pbeta\), Item KNN, and SLIM are consistently stronger: on the buy behavior, \(\pbeta\) obtains Recall@20 values approximately \(253\%\) higher than paper values and \(231\%\) higher than our POGCN result, with similar gaps on cart and favor. On Beibei, SLIM is the strongest method across the three behaviors: on buy, it improves over paper-reported POGCN by \(6.9\%\) and over our mean by \(15.9\%\); on cart, the gains increase to \(27.8\%\), \(34.0\%\), and \(34.3\%\) over the paper, original-code, and reproduced POGCN values, respectively. On Tenrec, POGCN remains competitive on some sparse behaviors, but is still often outperformed by MultVAE, SLIM, EASE-R, or GF-CF.

\paragraph{Summary} Overall, the released artifacts are insufficient to reproduce the values reported in the paper, and the experimental evidence does not support superiority over well-optimized, behavior-agnostic collaborative filtering baselines under our benchmark. Statistical significance testing confirms that POGCN never significantly outperforms all baselines, while at least one baseline significantly outperforms it in 72.7\% of measurements.

\subsubsection{\textbf{CDR}}
\citet{guo2024cdr} propose CDR, a contrastive method for tripartite graph recommendation, covering both group and bundle recommendation. The model pre-computes consistency and discrepancy graph signals using GCN limit theory and uses them in a contrastive divergence loss. The model combines a stage of pre-training with a subsequent fine-tuning phase.

\paragraph{Artifacts} The artifacts are partially usable. The code is executable, and the Mafengwo and Youshu datasets are included in the repository, together with seeded splitting code. The original fixed splits are not directly released, but they can be reconstructed from the raw data and code. The LastFM dataset, used in the appendix, is not shared.\footnote{We contacted the authors but they responded that they could no longer provide us the preprocessed data.} We also found inconsistencies in the dataset statistics reported in the paper: Mafengwo contains 539 items rather than the reported 1,513, while Youshu contains 4,433 users rather than the reported 8,039. The experimental setting is unusual, since only 5\% of tuple interactions are used for training, while 75\% are used for validation and 20\% for testing, in order to simulate near cold-start conditions. The hyperparameter tuning procedure is not described for either the proposed model or the baselines. The paper evaluates the methods with Recall and NDCG at cutoffs 10, 20 and 30.

\paragraph{Reproducibility} The complete results of our experiments are reported in Appendix~\ref{app:cdr}. The original implementation does not allow us to consistently reproduce the paper results, even when run with the provided hyperparameters. In our framework, CDR is not reproducible on Youshu: for instance, Recall@20 is $5.1\%$ lower than the result in the paper. On Mafengwo, the discrepancy is larger and seed variability is substantial: Recall@20 is 17.8\% lower than the result reported in the paper and has a relative standard deviation of $9.8\%$, and NDCG@20 is $22.8\%$ lower than the corresponding value reported in the paper, also exhibiting a relative standard deviation of $15.6\%$. Again, as we previously observed for POGCN, the across-run variability is high. We attribute this to the small test data size, particularly on Mafengwo, and we identified ties between item scores. These ties can produce different rankings depending on the tie-breaking rule, particularly when the sorting procedure is nondeterministic.

\paragraph{Benchmark} The benchmark comparison does not support the strength of the original empirical claim. On Youshu, CDR is clearly below strong classical baselines, despite using additional tripartite information. MultVAE improves over the paper--reported CDR results by approximately \(47.9\%\) in Recall@20. Remarkably, even the non-personalized TopPop baseline is about \(46.7\%\) higher. The same conclusion holds when considering our CDR results.
On Mafengwo, CDR is more competitive when using the reported values from the paper, achieving the best Recall@20 and Recall@30. However, our results are much lower, leading to different outcomes: MultVAE achieves a Recall@20 that is approximately \(9.8\%\) higher than CDR in our runs. Several other baselines collapse to very low values, sometimes reaching the same degenerate point \eg KNN-based, graph-based and linear models on Mafengwo, likely due to the atypical 5\% training split and the resulting cold-user/cold-item effects. Anyway, this does not change the main conclusion. 

\paragraph{Summary} Overall, although CDR has been developed for a specific task (item bundle and group recommendation), it is not competitive with general-purpose baselines. Statistical significance testing further supports this conclusion, with CDR never significantly outperforming all baselines and being significantly outperformed by at least one baseline in 83.3\% of measurements.

\subsubsection{\textbf{DCF}}
\citet{he2024dcf} propose a two-component denoising framework for recommendation datasets. Guided by longitudinal sample loss values of a given recommender backbone, the DCF model drops or re-labels selected interactions that are detected as noisy outliers. This framework is tested over four backbones and across three datasets covering different domains.

\paragraph{Artifacts} The released artifacts are partial. The shared code is runnable, but it does not include the initialization logic for one of the 4 analyzed backbones, NGCF. Pre-split datasets, originating from prior work, are shared. The actual split ratios appear inconsistent with the 80/10/10 ratio described in the paper. 
All datasets contain duplicate and overlapping data. The most notable example is the MovieLens-100K dataset, for which the validation set is fully replicated within the test data. In this particular case, we thus removed the validation set and created a new one from training data using an 80/20 ratio. The original paper does not mention an optimization strategy for hyperparameters, while disclosing some values and tuning ranges in the appendix. We reconstructed hyperparameter configurations for four of the 12 experiments as these were discussed on a GitHub issue in the paper's repository\footnote{\url{https://github.com/bruno686/DCF/issues/6}}, while we kept the code's default values for the others, except for one value in experiments involving MovieLens-100K\footnote{The default value of the \texttt{eval\_freq} hyperparameter caused model collapse on MovieLens-100K due to this dataset's small size. We lowered the default value of 2{,}000 to a value of 100.}. We contacted the authors for clarification, but we received no response.

\paragraph{Reproducibility} On two datasets, Adressa and Yelp, the results obtained from running the original code
are generally slightly lower than those reported in the original paper. The discrepancy can be attributed to the missing hyperparameter configurations and to the duplicated interactions. The only exception is the NGCF backbone over the Yelp dataset, for which Recall@20 improves by 2.5\% with respect to what was originally reported. 
On MovieLens-100K, the original code produces results much lower than those reported in the paper, plausibly because the complete hyperparameter configurations are unavailable and we could only rely on default values. The comparison is further complicated by the released data split, where the validation set is fully replicated in the test set, forcing us to generate a new validation split from the training data. Evaluating our ported implementation on this corrected split therefore leads, as expected, to substantially different and higher results. For instance, with the NeuMF backbone, the original code obtains Recall@20 values \(44.1\%\) lower than those reported in the paper, whereas our ported version is \(15.0\%\) higher on the new split.

\paragraph{Benchmark} The benchmark comparison shows that DCF does not outperform our baselines on any dataset.
On Adressa, MultVAE and \iALS, as well as a simple baseline such as TopPop, outperform
DCF in almost all cases according to both the original and our results. NeuMF achieves the narrowest gap on Recall@20: our ported version, which on average improves on the original by $4.8\%$, is $0.4\%$ lower than the non-personalized TopPop baseline. On MovieLens-100K and Yelp,
all baselines outperform DCF except for Random, Global Effects, and TopPop (only on Yelp). On MovieLens-100K, our port of the NeuMF backbone improves over the paper results as previously mentioned, while still being $4.1\%$ lower than that of TopPop and $30.8\%$ lower than MultVAE on Recall@20. On the Yelp dataset, NGCF, the most effective backbone, achieves results \(54.4\%\) lower than MultVAE and \(48.2\%\) lower than ItemKNN.

\paragraph{Summary} Overall, DCF reproducibility is limited by missing hyperparameter configurations and overlapping interactions. Although the paper does not claim state-of-the-art results, it claims that DCF improves its backbone models; however, our benchmark shows that DCF is often less effective than basic non-personalized baselines such as TopPop, regardless of the backbone. Statistical significance testing confirms DCF's limited competitiveness, with at least one baseline significantly outperforming it in 81.3\% of measurements, while DCF significantly outperforms all baselines in only 2.1\%.

\subsection{Sensitivity to the Reproducibility Threshold}
\label{subsec:threshold_sensitivity}

\begin{figure}[t]
    \centering
    \includegraphics[width=\textwidth]{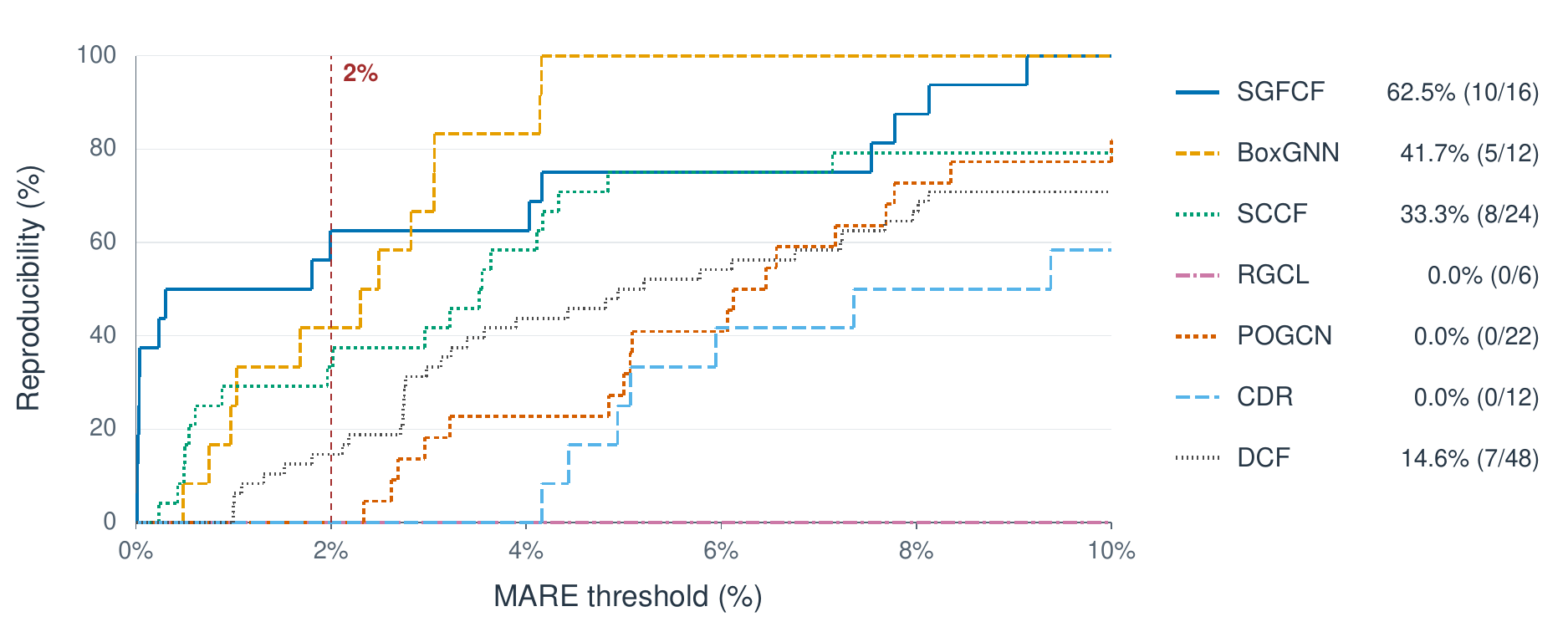}
    \caption{Sensitivity of reproducibility to the adopted
    relative error tolerance. Each curve shows the percentage
    of measurements considered reproducible as the tolerance
    increases.}
    \label{fig:threshold_sensitivity}
\end{figure}

To assess the sensitivity of our findings to the fixed
relative error tolerance of $2\%$,
Figure~\ref{fig:threshold_sensitivity} reports the
percentage of reproduced measurements as a function
of this tolerance.

The results reveal different patterns across methods.
BoxGNN is the first to reach 100\% reproducibility,
at approximately $4$--$5\%$. This rapid increase is
consistent with its high across-run variability
(Section~\ref{subsubsec:boxgnn}), which may explain
the discrepancies between our mean and the original
results obtained from a single run.
SGFCF, instead, achieves high reproducibility even
under strict tolerances, but improves much more slowly
thereafter. This is consistent with the systematic
discrepancies caused by overlapping data splits
(Section~\ref{subsubsec:sgfcf}), whose correction
prevents reproducing some of the originally reported,
potentially inflated results. The remaining methods exhibit more gradual increases in reproducibility, with SCCF showing a somewhat steeper trend.
This suggests that their reproduction errors span
a wider range of magnitudes, reflecting varying
degrees of non-reproducibility.
None of SCCF, RGCL, POGCN, CDR, DCF reaches 100\% reproducibility even at a $10\%$
tolerance, while RGCL remains at 0\%.

Overall, these findings show that a fixed threshold
can conceal important differences in the magnitude
and possible causes of reproducibility discrepancies,
ranging from relatively small deviations to
substantial errors that persist under more
permissive tolerances.

\section{Discussion \& Ways Forward}
\label{sec:discussion}
Overall, our study shows that previously identified major problems regarding reproducibility and insufficiently tuned baselines appear to persist in recommender systems research, even when considering top-level outlets. Since authors in most cases do not discuss systematic hyperparameter tuning of the baselines, we might speculate that baselines are often run with their \emph{default} hyperparameter settings. However, comparisons between a systematically tuned model and untuned baselines cannot provide reliable evidence regarding the relative effectiveness of the competing approaches \cite{DBLP:conf/recsys/SunY00Q0G20,DBLP:conf/sigir/ZhuDSMLCXZ22}. As demonstrated by Shehzad and Jannach~\cite{ShehzadJ23}, when tuned models are compared against models with random or default hyperparameters, virtually any approach can be \emph{declared a winner}. More broadly, our findings add to a growing body of work questioning reported performance gains of newly proposed recommendation methods over established baselines~\cite{Rendle2020NeuMF,RendleKZK22Revisiting,Anelli2023Challenging,RevisitingBPR2024,Benigni2026Diffusion}. Based on our reproduction attempts for seven papers published at ACM KDD, we conclude that, despite the accumulating evidence and increasing awareness of these methodological concerns, the problem remains unresolved.

Interestingly, the analyzed papers generally include a large number of baselines, with several studies comparing against ten to twelve competing methods. Considering a diverse set of baselines, particularly from different methodological families, is clearly a positive aspect of any experimental design. At the same time, systematically tuning a dozen often computationally demanding models across multiple datasets represents a substantial effort. Given that most papers provide little or no information about this process, it remains unclear to what extent comprehensive hyperparameter optimization was performed for all considered baselines. We therefore advocate for a more focused evaluation strategy that relies on a smaller set of carefully selected baselines, particularly methods that have repeatedly been identified as strong competitors in reproducibility studies, while ensuring that these baselines are tuned rigorously and transparently.

These concerns may become even more relevant with the increasing use of generative AI tools in machine learning research. As such tools reduce the effort required to develop new sophisticated architectures, technical novelty alone becomes an even less reliable indicator of scientific progress, reinforcing the importance of rigorous experimental evaluation and comparisons against properly optimized baselines to distinguish genuine advances from apparent, or ``phantom,'' progress.

Looking ahead, it appears necessary to further strengthen expectations regarding artifact sharing and research methodology in recommender systems research. Several leading machine learning and AI venues, including NeurIPS, ICML, and AAAI, have established explicit reproducibility guidelines and incorporate reproducibility-related questions into their review processes.\footnote{ACM Transactions on Recommender Systems, as a venue dedicated exclusively to recommender systems research, also provides methodological guidelines and explicitly prioritizes submissions accompanied by code artifacts~\cite{ShehzadJ23}.} Such measures, together with incentive mechanisms such as ACM Artifact Badging,\footnote{\url{https://www.acm.org/publications/policies/artifact-review-and-badging-current}} can help raise awareness of methodological best practices and promote higher research standards across the field. Furthermore, several conference series have established dedicated \emph{reproducibility tracks}. Introducing a similar initiative within the ACM KDD conference series could provide an additional mechanism for encouraging rigorous empirical evaluation and facilitating independent verification of published results.

Another potential mechanism to address the issues highlighted in our study is to encourage authors to adopt dedicated \emph{reporting guidelines} for papers introducing new machine learning models for recommender systems. At present, many studies follow a fairly standard evaluation structure consisting of the following components: \emph{Datasets, Evaluation Protocol and Metrics, Baselines, Implementation Details\footnote{This subsection often includes hyperparameter settings of the proposed model as well as hardware specifications.}, Results, Ablation Studies, and Hyperparameter Sensitivity Analysis.} While each of these elements is important, we frequently observe that essential methodological details are still omitted. Formal reporting guidelines could help operationalize existing author instructions more concretely and systematically. Such guidelines may emphasize aspects that are often underreported in the current literature, including: \textit{(i)} an explicit statement or reiteration of the research hypothesis (i.e., why the proposed model is expected to improve performance), \textit{(ii)} clear justifications for the choice of datasets, evaluation metrics, and baseline models, \textit{(iii)} detailed hyperparameter tuning procedures for \emph{both} the proposed method and all baselines, and \textit{(iv)} the inclusion of statistical significance testing for the reported results.
In addition, authors may in the future be supported by (AI-based) tools that automatically assess the completeness of shared artifacts for reproducibility. Such tools could check for the presence of central components such as baseline implementations, data preprocessing scripts, hyperparameter ranges, and search strategies, thereby helping to reduce unintentional omissions and improve overall reproducibility.

\section{Summary}
While our study may be concerning, there are clear pathways to reliable progress. By applying rigorous baseline tuning, transparent hyperparameter reporting, and stronger artifact sharing, the community can overcome current shortcomings and reach lasting and verifiable advances.  Artifact badging, reproducibility checklists in reviews, and dedicated reproducibility tracks are established measures that support this direction. Concrete reporting guidelines and emerging tool support to automatically assess artifact completeness can help make robust, independently verifiable results the norm.


\bibliographystyle{ACM-Reference-Format}
\bibliography{bibliography}

\clearpage
\appendix

\section{Full List of Baselines}
The full set of baselines we used in our experiments includes 13 collaborative algorithms, most of which were also included in earlier reproducibility studies~\cite{ferraridacrema2020tois,ferraridacremaetal2020cikm}:

\paragraph{Non-personalized Approaches}
\begin{itemize}
    \item \textbf{Random}: A non-personalized method recommending random items the user has not yet interacted with.
    \item \textbf{TopPop}: A non-personalized method recommending the most popular items to all users.
    \item \textbf{Global Effects}: A non-personalized method where the item score is the average of all ratings it has received. The denominator includes a constant term to penalize the scores of items with low support.
\end{itemize}

\paragraph{Collaborative Nearest-Neighbor Techniques}
\begin{itemize}
    \item \textbf{User KNN}: A user-based nearest-neighbor algorithm~\cite{DBLP:conf/cscw/ResnickISBR94}, with cosine similarity and shrinkage~\cite{bell2007improved}.
    \item \textbf{Item KNN}: An item-based nearest-neighbor algorithm~\cite{DBLP:conf/www/SarwarKKR01}, with cosine similarity and shrinkage~\cite{bell2007improved}.
\end{itemize}

\paragraph{Graph-based Approaches}
\begin{itemize}
    \item \textbf{\palpha}: A graph-based method modeling a random walk on the bipartite graph of user-item interactions.
    \item \textbf{\pbeta}: A graph-based method that uses a two-step random walk from users to items and vice versa, where transition probabilities are computed from the normalized ratings~\cite{DBLP:journals/tiis/PaudelCNB17}.
    \item \textbf{GF-CF}: A graph-based method that is based on a low-pass filter and has a closed-form solution~\cite{DBLP:conf/cikm/ShenWZSZLL21}.
\end{itemize}

\paragraph{Item-Based Machine Learning}
\begin{itemize}
    \item \textbf{\EASER}: An ``embarrassingly shallow'' linear model with strong connections to autoencoders and a closed-form solution~\cite{DBLP:conf/www/Steck19}.
    \item \textbf{SLIM}: An item-based model that uses linear regression and the ElasticNet loss to compute the item similarity~\cite{DBLP:conf/icdm/NingK11}.
\end{itemize}

\paragraph{Matrix Factorization Techniques}
\begin{itemize}
    \item \textbf{PureSVD}: A matrix factorization method based on the truncated SVD decomposition of the user-item interaction matrix~\cite{DBLP:conf/recsys/CremonesiKT10}.\footnote{We use a standard SVD decomposition method provided in the \small{\texttt{scikit-learn}}  \footnotesize package for Python.}
    \item \textbf{\iALS}: A matrix factorization method for ranking tasks based on alternating least-squares~\cite{DBLP:conf/icdm/HuKV08}.

\end{itemize}

\paragraph{Autoencoders}
\begin{itemize}
    \item \textbf{MultVAE}: A variational autoencoder that assumes a multinomial likelihood for user-item interactions \cite{DBLP:conf/www/LiangKHJ18}.
\end{itemize}

The hyperparameter ranges and distributions are the same as those used in \cite{ferraridacrema2020tois,ferraridacremaetal2020cikm,Benigni2026Diffusion,DBLP:journals/tois/DacremaBF26}, and are reported in Appendix \ref{app:baseline-hparams} for completeness.
Note that occasionally \textbf{\EASER} results are omitted in some settings because its memory requirements exceed the 64 GB available on our server.

\newpage
\section{Baseline Hyperparameter Ranges}
\label{app:baseline-hparams}
In this section we report the hyperparameter ranges and distributions for all the baselines in our experiments, see Table \ref{tab:hyperparameters_our_baselines-KNN} (Nearest-Neighbor),
\ref{tab:hyperparameters_our_baselines-graph_based} (Graph-based),
\ref{tab:hyperparameters_our_baselines-IB_ML} (Item-based Machine Learning),
\ref{tab:hyperparameters_our_baselines-MF} (Matrix Factorization), and
\ref{tab:hyperparameters_our_baselines-AE} (Autoencoder).

\makeatletter
\newcommand\footnoteref[1]{\protected@xdef\@thefnmark{\ref{#1}}\@footnotemark}
\makeatother

\begin{table*}[tbp]
    \begin{minipage}{\textwidth}
    \footnotesize
    \centering
    \begin{tabular}{cl|cccc}
    \toprule
    Algorithm	& Hyperparameter	&  Range	 & Type     & Distribution	\\
    \midrule
    \multirow{5}{*}{\begin{tabular}{c}User KNN, Item KNN \end{tabular}}  	
    				&topK	        & 5 - 1000 	& Integer   & uniform 	\\
    				&shrink	        & 0 - 1000 	& Integer   & uniform 	\\
    				&similarity	    & cosine 	& Categorical 	& 	\\
    				&normalize\footnote{\label{foot:knn_normalize}The \emph{normalize} hyperparameter in KNNs refers to the use of the denominator when computing the similarity.} 	    & True, False 	& Categorical 	& 	\\
    				&feature weighting	& none, TF-IDF, BM25 	& Categorical 	& 	\\
	\bottomrule
   	\end{tabular}
   	\end{minipage}
    \caption{Hyperparameter ranges and distributions for our Nearest-Neighbor baselines.}
    \label{tab:hyperparameters_our_baselines-KNN}
\end{table*}

\begin{table*}[tbp]
    \begin{minipage}{\textwidth}
    \footnotesize
    \centering
    \begin{tabular}{cl|cccc}
    \toprule
    Algorithm	& Hyperparameter	&  Range	 & Type     & Distribution	\\
    \midrule
    \multirow{3}{*}{\palpha}  	
     				&topK	        & 5 - 1000 	& Integer   & uniform 	\\
     				&alpha	        & 0 - 2	& Real   & uniform 	\\
     				&normalize similarity\footnote{\label{foot:normalize_similarity}The \emph{normalize similarity} hyperparameter refers to applying L1 regularization on the rows of the similarity matrix.}	& True, False 	& Categorical 	& 	\\
    \midrule
    \multirow{4}{*}{\pbeta}  	
    				&topK	        & 5 - 1000 	& Integer   & uniform 	\\
    				&alpha	        & 0 - 2	& Real   & uniform 	\\
    				&beta	        & 0 - 2	& Real   & uniform 	\\
    				&normalize similarity\footnoteref{foot:normalize_similarity}	& True, False 	& Categorical 	& 	\\
    \midrule
    \multirow{3}{*}{GF-CF}  	
    				&alpha	        &$10^{-3}$ - $10^{+3}$     & Real   & log-uniform 	\\
    				&num factors	& 1 - 350  	 & Integer   & uniform 	\\
	\bottomrule
   	\end{tabular}
   	\end{minipage}
    \caption{Hyperparameter ranges and distributions for our Graph-based baselines.}
    \label{tab:hyperparameters_our_baselines-graph_based}
\end{table*}

\begin{table*}[tbp]
    \begin{minipage}{\textwidth}
    \footnotesize
    \centering
    \begin{tabular}{ll|ccl}
    \toprule
    Algorithm	& Hyperparameter	&  Range	 & Type     & Distribution	\\
    \midrule
    \multirow{1}{*}{\EASER}  	
    				&l2 norm	& $10^{0}$ - $10^{+7}$     & Real   & log-uniform 	\\
                    & normalize matrix & True, False      & Categorical   & \\
                    & topK      & None                      & Categorical & \\
    \midrule
    \multirow{3}{*}{SLIM}  	
    				&topK	        & 5 - 1000 	& Integer   & uniform 	\\
    				&l1 ratio	    & $10^{-5}$ - $10^{0}$     & Real   & log-uniform 	\\
    				&alpha	        & $10^{-3}$ - $10^{0}$     & Real   & uniform 	\\
	\bottomrule
   	\end{tabular}
   	\end{minipage}
    \caption{Hyperparameter ranges and distributions for our Item-based Machine Learning baselines.}
    \label{tab:hyperparameters_our_baselines-IB_ML}
\end{table*}

\begin{table*}[tbp]
    \begin{minipage}{\textwidth}
    \footnotesize
    \centering
    \begin{tabular}{ll|ccl}
    \toprule
    Algorithm	& Hyperparameter	&  Range	 & Type     & Distribution	\\
    \midrule
    \multirow{10}{*}{MultVAE}  	
                &epochs	        & 1 - 500\footnote{\label{foot:epochs_lower_slow}The number of epochs is lower due to the algorithm being slower, but converging in a lower number of epochs.} 	    & Integer 	& early-stopping 	\\
                &learning rate  & $10^{-6}$ - $10^{-2}$     & Real   & log-uniform 	\\
                &l2 reg         & $10^{-6}$ - $10^{-2}$     & Real   & log-uniform 	\\
                &dropout        & $0$ - $0.8$     & Real   & uniform 	\\
                &annealing steps  & $10^{5}$ - $6\cdot 10^{5}$     & Integer   & uniform \\
                &anneal cap     & $0$ - $0.6$     & Real   & uniform 	\\
                &batch size	    & 128, 256, 512, 1024                & Categorical 	& 	\\
                &encoding size  & 1 - 512     & Integer   & uniform 	\\
                &layer size multiplier\footnote{This hyperparameter is used to generate the decoder architecture. Starting from the encoding size the size of the next hidden layer is computed as the product of the previous one and the layer multiplier. The process terminates when either the desired number of hidden layers is reached or any further hidden layer added would exceed the size of the input data.}  & 2 - 10     & Integer   & uniform 	\\
                &max n hidden layers    & 2 - 4     & Integer   & uniform 	\\
	\bottomrule
   	\end{tabular}
   	\end{minipage}
    \caption{Hyperparameter ranges and distributions for our Autoencoder baselines.}
    \label{tab:hyperparameters_our_baselines-AE}
\end{table*}

\begin{table*}[tbp]
    \begin{minipage}{\textwidth}
    \footnotesize
    \centering
    \begin{tabular}{ll|ccl}
    \toprule
    Algorithm	& Hyperparameter	&  Range	 & Type     & Distribution	\\
    \midrule
     \multirow{1}{*}{PureSVD}  	
     				&num factors	& 1 - 350 	& Integer   & uniform 	\\
    \midrule
    \multirow{6}{*}{\iALS}  	
    				&num factors    & 1 - 200\footnote{\label{foot:num_factor_lower_slow}The number of factors is lower due to the algorithm being slower.} 	    & Integer       & uniform 	\\
    				&epochs	        & 1 - 300\footnote{\label{foot:epochs_lower_slow}The number of epochs is lower due to the algorithm being slower, but converging in a lower number of epochs.} 	& Integer 	& early-stopping 	\\
    				&confidence scaling	&linear, log    & Categorical 	& 	\\
    				&alpha	    & $10^{-3}$ - $50$ \footnote{\label{foot:hyperparameter_value_original_article}The maximum value of this hyperparameter had been suggested in the article proposing the algorithm.}      & Real   & log-uniform 	\\
    				&epsilon	& $10^{-3}$ - $10^{+1}$ \footnoteref{foot:hyperparameter_value_original_article}     & Real   & log-uniform 	\\
    				&reg	    & $10^{-5}$ - $10^{-2}$     & Real   & log-uniform 	\\
	\bottomrule
   	\end{tabular}
   	\end{minipage}
    \caption{Hyperparameter ranges and distributions for our Matrix Factorization baselines.}
    \label{tab:hyperparameters_our_baselines-MF}
\end{table*}

\FloatBarrier
\section{Full Experimental Results}
\label{app:complete-results}

\subsection{SGFCF}
\label{app:sgfcf}
The hyperparameters extracted from the available artifacts are reported in Table \ref{tab:SGFCF_hyperparameters}. The test set results for SGFCF and all baseline algorithms are reported in Table \ref{tab:SGFCF_results_citeulike} for CiteULike, Table \ref{tab:SGFCF_results_citeulike_sparse} for CiteULike-Sparse, Table \ref{tab:SGFCF_results_gowalla} for Gowalla, Table \ref{tab:SGFCF_results_gowalla_sparse} for Gowalla-Sparse, Table \ref{tab:SGFCF_results_yelp} for Yelp, Table \ref{tab:SGFCF_results_yelp_sparse} for Yelp-Sparse, Table \ref{tab:SGFCF_results_pinterest} for Pinterest, and Table \ref{tab:SGFCF_results_pinterest_sparse} for Pinterest-Sparse. These tables also include the test set results obtained with the configuration selected through our additional hyperparameter optimization, denoted as ``SGFCF (our tuning).''

Notably, the results reported in the original paper do not coincide with those labeled as ``SGFCF (paper)'' in our tables. This discrepancy is caused by an evaluation error in the original implementation: metrics labeled as @10 include ranks 1 through 11 because the zero-based rank is tested using the condition $k \leq 10$. Consequently, the originally reported ``@10'' results correspond to a cutoff of 11 rather than 10.

All results presented in our tables use the correct cutoff of 10. To obtain the results that should have been reported in the original paper, we first verified that the unmodified implementation reproduces the published results on all datasets. We then corrected the cutoff condition and re-executed the original implementation. The resulting corrected @10 values are reported under the label ``SGFCF (paper).''

\subsubsection{Additional Tuning Experiments}
\label{app:sgfcf_tuning}

Given the strong performance of SGFCF and the unavailability of the validation splits used in the original work, we performed an additional hyperparameter optimization for each dataset--density setting using our internal validation splits.

Specifically, we divided each original training set into internal training and validation subsets, following the same strategy adopted for the baseline algorithms. We then optimized the SGFCF hyperparameters separately for each dataset--density setting over the search space reported in Table~9. For each setting, we ran 50 trials of Bayesian optimization and selected the configuration achieving the best performance on the internal validation set. This configuration was subsequently evaluated on the original test set using the corrected cutoff of 10 and the same evaluation protocol adopted for the baselines, including the removal of overlapping train--test interactions. Its test set performance is reported as ``SGFCF (our tuning)'' in Tables~10--17, alongside ``SGFCF (ours)'', which uses the hyperparameters released by the original authors.

Overall, the configurations selected by our validation-based optimization generally yield lower test set effectiveness than those using the released hyperparameters, with decreases typically in the range of 5--15\%. With the released hyperparameters, SGFCF outperforms all available baselines in 12 of the 16 evaluated measurements, compared with 2 measurements under our independently optimized configurations. Nevertheless, SGFCF remains among the three strongest methods in almost all settings.

To examine the behavior of the hyperparameter selection procedure directly, we also evaluated both configurations on each internal validation set: ``SGFCF (ours)'', which uses the released hyperparameters, and ``SGFCF (our tuning)'', which uses the configuration selected by our 50-trial optimization. These validation-only comparisons are reported in Tables~18--25. Unlike Tables~10--17, they contain only validation set performance and do not report test set results.

The purpose of this comparison is to determine which configuration would be preferred if model selection were based exclusively on validation performance. Because neither the original validation data nor sufficiently detailed information about the original tuning protocol is available, this comparison provides an indirect sanity check rather than a reconstruction of the original selection procedure. Strong test set performance accompanied by substantially weaker validation performance could raise concerns about how a configuration was selected. Conversely, strong validation performance would be consistent with validation-based selection, although it would not conclusively establish how the original tuning was conducted.

We find that the released hyperparameters generally outperform the configurations selected by our optimization on the internal validation sets as well. Thus, the released configurations would also generally have been preferred according to our validation data, providing no evidence from this check that they were selected improperly using test set information. Their stronger performance suggests that our 50-trial search did not recover equally effective configurations in most settings, potentially because the original optimization was more thorough or employed a more effective search procedure.

  \begin{table*}[!htbp]
    \caption{Hyperparameter values of SGFCF used in the reproducibility experiments.}%
    \label{tab:SGFCF_hyperparameters}%
    \centering
\small
\begin{adjustbox}{max width=\linewidth}
\begin{tabular}{l|cccccc}
\toprule
 & alpha & beta\_1 & beta\_2 & eps & gamma & k \\
Dataset &  &  &  &  &  &  \\
\midrule
citeulike & 0 & 0.7 & 1.1 & 0.28 & 1.5 & 1000 \\
citeulike sparse & 2.3 & 4.3 & 5.1 & 0.5 & 0.05 & 110 \\
gowalla & 0 & 0.3 & 2.5 & 0.34 & 1.6 & 650 \\
gowalla sparse & 4.8 & 2.5 & 6.5 & 0.5 & 0.02 & 110 \\
pinterest & 0 & 0.9 & 1 & 0.37 & 0.3 & 300 \\
pinterest sparse & 0 & 2 & 2.4 & 0.37 & 0.07 & 60 \\
yelp & 19 & 1 & 1.3 & 0.5 & 0.5 & 250 \\
yelp sparse & 5.3 & 2 & 5 & 0.5 & 0.025 & 50 \\
\bottomrule
\end{tabular}

\end{adjustbox}%
  \end{table*}%

\begin{table*}[tbp]
    \begin{minipage}{\textwidth}
    \footnotesize
    \centering
    \caption{Hyperparameter ranges and distributions for SGFCF in ``tuning'' experiments.}
    \label{tab:hyperparameters-SGFCF-tuning}
    \begin{tabular}{l|lcll}
    \toprule
    Hyperparameter	&  Range	 & Type     & Distribution	& Constraint \\
    \midrule  	
    eps             & 0.0 - 0.5 & Real     & uniform       &            \\
    alpha           & 0.0 - 25.0 & Real     & uniform       &            \\
    beta 1          & 0.0 - 10.0 & Real     & uniform       &   beta 1 $\leq$ beta 2         \\
    beta 2          & 0.0 - 10.0 & Real     & uniform       &   beta 1 $\leq$ beta 2         \\
    gamma           & 0.0 - 2.5 & Real     & uniform       &            \\
    k               & 1 - 1000 & Integer     & uniform       &            \\
	\bottomrule
   	\end{tabular}
   	\end{minipage}
\end{table*}

\resulttable[citeulike]{tables/SGFCF/results_citeulike}{SGFCF}{CiteULike}

\resulttable[citeulike_sparse]{tables/SGFCF/results_citeulike_sparse}{SGFCF}{CiteULike-Sparse}

\resulttable[gowalla]{tables/SGFCF/results_gowalla}{SGFCF}{Gowalla}

\resulttable[gowalla_sparse]{tables/SGFCF/results_gowalla_sparse}{SGFCF}{Gowalla-Sparse}

\resulttable[yelp]{tables/SGFCF/results_yelp}{SGFCF}{Yelp}

\resulttable[yelp_sparse]{tables/SGFCF/results_yelp_sparse}{SGFCF}{Yelp-Sparse}

\resulttable[pinterest]{tables/SGFCF/results_pinterest}{SGFCF}{Pinterest}

\resulttable[pinterest_sparse]{tables/SGFCF/results_pinterest_sparse}{SGFCF}{Pinterest-Sparse}


\resulttabletune[tuning_validation_citeulike]{tables/SGFCF/results_tuning_validation_citeulike}{SGFCF}{CiteULike}

\resulttabletune[tuning_validation_citeulike_sparse]{tables/SGFCF/results_tuning_validation_citeulike_sparse}{SGFCF}{CiteULike-Sparse}

\resulttabletune[tuning_validation_gowalla]{tables/SGFCF/results_tuning_validation_gowalla}{SGFCF}{Gowalla}

\resulttabletune[tuning_validation_gowalla_sparse]{tables/SGFCF/results_tuning_validation_gowalla_sparse}{SGFCF}{Gowalla-Sparse}

\resulttabletune[tuning_validation_yelp]{tables/SGFCF/results_tuning_validation_yelp}{SGFCF}{Yelp}

\resulttabletune[tuning_validation_yelp_sparse]{tables/SGFCF/results_tuning_validation_yelp_sparse}{SGFCF}{Yelp-Sparse}

\resulttabletune[tuning_validation_pinterest]{tables/SGFCF/results_tuning_validation_pinterest}{SGFCF}{Pinterest}

\resulttabletune[tuning_validation_pinterest_sparse]{tables/SGFCF/results_tuning_validation_pinterest_sparse}{SGFCF}{Pinterest-Sparse}

\FloatBarrier
\subsection{BoxGNN}
\label{app:boxgnn}
The hyperparameters are reported in Table \ref{tab:BoxGNN_hyperparameters}, as extracted from the available artifacts. Results for all datasets and baseline algorithms are reported in Table \ref{tab:BoxGNN_results_e-shop} for E-Shop, Table \ref{tab:BoxGNN_results_lastfm} for LastFM and Table \ref{tab:BoxGNN_results_movielens} for MovieLens.

  \begin{table*}[!htbp]
    \caption{Hyperparameter values of BoxGNN used in the reproducibility experiments.}%
    \label{tab:BoxGNN_hyperparameters}%
    \centering
\small
\begin{adjustbox}{max width=\linewidth}
\begin{tabular}{l|ccc}
\toprule
Dataset & e-shop & lastfm & movielens \\
Hyperparameter &  &  &  \\
\midrule
batch\_size & 1024 & 1024 & 1024 \\
beta & 0.2 & 0.3 & 0.2 \\
context\_hops & 2 & 3 & 3 \\
dim & 64 & 64 & 64 \\
epochs & [215.0, 185.0, 310.0, 290.0, 170.0] & [50.0, 40.0, 50.0, 55.0, 15.0] & [20.0, 75.0, 60.0, 45.0, 35.0] \\
graph\_type & all & all & all \\
l2 & 1e-05 & 1e-05 & 1e-05 \\
logit\_cal & box & box & box \\
lr & 0.0001 & 0.0001 & 0.0001 \\
mess\_dropout & True & True & True \\
mess\_dropout\_rate & 0.1 & 0.1 & 0.1 \\
node\_dropout & True & True & True \\
node\_dropout\_rate & 0.5 & 0.5 & 0.5 \\
tau & 1.0 & 1.0 & 1.0 \\
test\_batch\_size\_item & 1024 & 1024 & 1024 \\
\bottomrule
\end{tabular}

\end{adjustbox}%
  \end{table*}%

\resulttable[e-shop]{tables/BoxGNN/results_e-shop}{BoxGNN}{E-Shop}

\resulttable[lastfm]{tables/BoxGNN/results_lastfm}{BoxGNN}{LastFM}

\resulttable[movielens]{tables/BoxGNN/results_movielens}{BoxGNN}{MovieLens}

\FloatBarrier
\subsection{RGCL}
\label{app:rgcl}
The hyperparameters are reported in Table \ref{tab:RGCL_hyperparameters}, as extracted from the available artifacts. Results for the MovieLens-1M dataset and baseline algorithms are reported in Table \ref{tab:RGCL_results_ml-1m}.

  \begin{table*}[!htbp]
    \caption{Hyperparameter values of RGCL used in the reproducibility experiments.}%
    \label{tab:RGCL_hyperparameters}%
    \centering
\small
\begin{adjustbox}{max width=\linewidth}
\begin{tabular}{l|c}
\toprule
Dataset & ml-1m \\
Hyperparameter &  \\
\midrule
alpha & 0.01 \\
decay & 0.9 \\
embedding\_size & 64 \\
epochs & [14.0, 15.0, 20.0, 20.0, 19.0] \\
eps & 0.005 \\
layer\_num & 1 \\
learning\_rate & 0.001 \\
mu & 0.1 \\
optimizer\_type & adam \\
reg\_weight & 0.01 \\
sp\_iter & 1 \\
tau & 0.2 \\
train\_bs & 4096 \\
weight\_decay & 0.0 \\
\bottomrule
\end{tabular}

\end{adjustbox}%
  \end{table*}%

\resulttable[ml-1m]{tables/RGCL/results_ml-1m}{RGCL}{MovieLens-1M}

\FloatBarrier
\subsection{SCCF}
\label{app:sccf}
The hyperparameters are reported in Table \ref{tab:SCCF_hyperparameters}, as extracted from the available artifacts. Results for all datasets and baseline algorithms are reported in Table \ref{tab:SCCF_results_Beauty} for Amazon-Beauty, Table \ref{tab:SCCF_results_Gowalla} for Gowalla, Table \ref{tab:SCCF_results_Yelp} for Yelp and Table \ref{tab:SCCF_results_Pinterest} for Pinterest.

  \begin{table*}[!htbp]
    \caption{Hyperparameter values of SCCF used in the reproducibility experiments.}%
    \label{tab:SCCF_hyperparameters}%
    \centering
\small
\begin{adjustbox}{max width=\linewidth}
\begin{tabular}{l|cccc}
\toprule
Dataset & beauty & gowalla & pinterest & yelp \\
Hyperparameter &  &  &  &  \\
\midrule
embedding\_size & 64 & 64 & 64 & 64 \\
encoder\_name & MF & MF & MF & MF \\
epochs & [176.0, 290.0, 286.0, 241.0, 257.0] & [293.0, 272.0, 277.0, 295.0, 289.0] & [139.0, 266.0, 193.0, 118.0, 270.0] & [284.0, 280.0, 249.0, 150.0, 215.0] \\
learning\_rate & 10.0 & 10.0 & 10.0 & 10.0 \\
n\_layers & 3 & 3 & 3 & 3 \\
optimizer\_type & sgd & sgd & sgd & sgd \\
temperature & 0.25 & 0.1 & 0.1 & 0.2 \\
train\_bs & 10000 & 100000 & 60000 & 100000 \\
weight\_decay & 0.0 & 0.0 & 0.0 & 0.0 \\
\bottomrule
\end{tabular}

\end{adjustbox}%
  \end{table*}%

\resulttable[Beauty]{tables/SCCF/results_Beauty}{SCCF}{Amazon-Beauty}

\resulttable[Gowalla]{tables/SCCF/results_Gowalla}{SCCF}{Gowalla}

\resulttable[Yelp]{tables/SCCF/results_Yelp}{SCCF}{Yelp}

\resulttable[Pinterest]{tables/SCCF/results_pinterest}{SCCF}{Pinterest}

\FloatBarrier
\subsection{POGCN}
\label{app:pogcn}
The hyperparameters are reported in Table \ref{tab:POGCN_hyperparameters}, as extracted from the available artifacts. Unlike single-behavior baselines, POGCN is designed for multi-behavior recommendation scenarios. Consequently, evaluation is performed across multiple distinct interaction types for each dataset. Results for the Beibei dataset across Buy, Cart, and Click behaviors are presented in Tables \ref{tab:POGCN_results_beibei_buy}, \ref{tab:POGCN_results_beibei_cart}, and \ref{tab:POGCN_results_beibei_click}, respectively. Similarly, evaluation on the Taobao dataset covers Buy, Cart, Click, and Favourite interaction types, reported in Tables \ref{tab:POGCN_results_taobao_buy}--\ref{tab:POGCN_results_taobao_fav}. Finally, results for the Tenrec dataset across Click, Follow, Like, and Share behaviors are detailed in Tables \ref{tab:POGCN_results_tenrec_click}--\ref{tab:POGCN_results_tenrec_share}.

  \begin{table*}[!htbp]
    \caption{Hyperparameter values of POGCN used in the reproducibility experiments.}%
    \label{tab:POGCN_hyperparameters}%
    \centering
\small
\begin{adjustbox}{max width=\linewidth}
\begin{tabular}{l|ccccccccccc}
\toprule
 & bpr\_batch\_size & decay & dropout & epochs & keep\_prob & latent\_dim\_rec & level & lightGCN\_n\_layers & lr & sample\_level & test\_u\_batch\_size \\
Dataset &  &  &  &  &  &  &  &  &  &  &  \\
\midrule
beibei / buy & 2048 & 0.0001 & 0 & [55.0, 50.0, 50.0, 50.0, 55.0] & 0.6 & 64 & 1.0 & 3 & 0.001 & 1.0 & 100 \\
beibei / cart & 2048 & 0.0001 & 0 & nan & 0.6 & 64 & 1 & 3 & 0.001 & 1 & 100 \\
beibei / click & 2048 & 0.0001 & 0 & nan & 0.6 & 64 & 1 & 3 & 0.001 & 1 & 100 \\
taobao / buy & 2048 & 0.0001 & 0 & [140.0, 180.0, 185.0, 185.0, 145.0] & 0.6 & 64 & 1.0 & 3 & 0.001 & 1.0 & 100 \\
taobao / cart & 2048 & 0.0001 & 0 & nan & 0.6 & 64 & 1 & 3 & 0.001 & 1 & 100 \\
taobao / click & 2048 & 0.0001 & 0 & nan & 0.6 & 64 & 1 & 3 & 0.001 & 1 & 100 \\
taobao / fav & 2048 & 0.0001 & 0 & nan & 0.6 & 64 & 1 & 3 & 0.001 & 1 & 100 \\
tenrec / click & 2048 & 0.0001 & 0 & nan & 0.6 & 64 & 1 & 3 & 0.001 & 1 & 100 \\
tenrec / follow & 2048 & 0.0001 & 0 & [165.0, 185.0, 100.0, 60.0, 200.0] & 0.6 & 64 & 1.0 & 3 & 0.001 & 1.0 & 100 \\
tenrec / like & 2048 & 0.0001 & 0 & nan & 0.6 & 64 & 1 & 3 & 0.001 & 1 & 100 \\
tenrec / share & 2048 & 0.0001 & 0 & nan & 0.6 & 64 & 1 & 3 & 0.001 & 1 & 100 \\
\bottomrule
\end{tabular}

\end{adjustbox}%
  \end{table*}%


\resulttable[beibei_buy]{tables/POGCN/results_beibei_buy}{POGCN}{Beibei}[Buy behaviour]

\resulttable[beibei_cart]{tables/POGCN/results_beibei_cart}{POGCN}{Beibei}[Cart behaviour]

\resulttable[beibei_click]{tables/POGCN/results_beibei_click}{POGCN}{Beibei}[Click behaviour]

\resulttable[taobao_buy]{tables/POGCN/results_taobao_buy}{POGCN}{Taobao}[Buy behaviour]

\resulttable[taobao_cart]{tables/POGCN/results_taobao_cart}{POGCN}{Taobao}[Cart behaviour]

\resulttable[taobao_click]{tables/POGCN/results_taobao_click}{POGCN}{Taobao}[Click behaviour]

\resulttable[taobao_fav]{tables/POGCN/results_taobao_fav}{POGCN}{Taobao}[Favourite behaviour]

\resulttable[tenrec_click]{tables/POGCN/results_tenrec_click}{POGCN}{Tenrec}[Click behaviour]

\resulttable[tenrec_follow]{tables/POGCN/results_tenrec_follow}{POGCN}{Tenrec}[Follow behaviour]

\resulttable[tenrec_like]{tables/POGCN/results_tenrec_like}{POGCN}{Tenrec}[Like behaviour]

\resulttable[tenrec_share]{tables/POGCN/results_tenrec_share}{POGCN}{Tenrec}[Share behaviour]

\FloatBarrier
\subsection{CDR}
\label{app:cdr}
The hyperparameters are reported in Table \ref{tab:CDR_hyperparameters}, as extracted from the available artifacts. Results for all datasets and baseline algorithms are reported in Table \ref{tab:CDR_results_mafengwo} for Mafengwo and Table \ref{tab:CDR_results_youshu} for Youshu.

  \begin{table*}[!htbp]
    \caption{Hyperparameter values of CDR used in the reproducibility experiments.}%
    \label{tab:CDR_hyperparameters}%
    \centering
\small
\begin{adjustbox}{max width=\linewidth}
\begin{tabular}{l|cc}
\toprule
Dataset & mafengwo & youshu \\
Hyperparameter &  &  \\
\midrule
batch\_size\_member & 512 & 512 \\
batch\_size\_tuple & 96 & 128 \\
embedding\_dim & 64 & 64 \\
epochs & [3.0, 3.0, 1.0, 3.0, 2.0] & [18.0, 23.0, 17.0, 25.0, 16.0] \\
gamma & 0.0001 & 0.0001 \\
tau\_member & 3.8 & 1 \\
tau\_tuple & 1 & 0.3 \\
\bottomrule
\end{tabular}

\end{adjustbox}%
  \end{table*}%

\resulttable[mafengwo]{tables/CDR/results_mafengwo}{CDR}{Mafengwo}

\resulttable[youshu]{tables/CDR/results_youshu}{CDR}{Youshu}

\FloatBarrier
\subsection{DCF}
\label{app:dcf}
The hyperparameters are reported in Table \ref{tab:DCF_hyperparameters}, as extracted from the available artifacts. Hyperparameters for 4 experiments out of 12 (Adressa dataset -- GMF backbone, Adressa dataset -- NeuMF backbone, MovieLens-100K dataset -- GMF backbone, and MovieLens-100K dataset -- NeuMF backbone) were recovered from Github issue \#6\footnote{\url{https://github.com/bruno686/DCF/issues/6}} in the original code's repository. The remaining experiments use default hyperparameter values, retrieved from the original code. Additionally, the \texttt{eval\_freq} hyperparameter was set to 100 for two experiments (MovieLens-100K dataset -- NGCF backbone, and MovieLens-100K dataset -- LightGCN backbone) to avoid model collapse. This was caused by the structure of the training pipeline: model weights were saved upon intermediate evaluations on the validation set, triggered after training for \texttt{eval\_freq} iterations. On a smaller dataset such as MovieLens-100K, a full training would last fewer iterations: no intermediate evaluation would be triggered, so the model would retain random weights for the final test, obtaining results consistent with our Random baseline.

Result tables are organized by dataset and backbone: for Adressa, Tables \ref{tab:DCF_results_adressa-gmf}, \ref{tab:DCF_results_adressa-ngcf}, \ref{tab:DCF_results_adressa-neumf}, and \ref{tab:DCF_results_adressa-lightgcn} report results for the GMF, NGCF, NeuMF, and LightGCN backbones, respectively. Following the same backbone order, results for the MovieLens-100K dataset are reported in Tables \ref{tab:DCF_results_ml-100k-gmf}, \ref{tab:DCF_results_ml-100k-ngcf}, \ref{tab:DCF_results_ml-100k-neumf}, and \ref{tab:DCF_results_ml-100k-lightgcn}, while results for the Yelp dataset are reported in Tables \ref{tab:DCF_results_yelp-gmf}, \ref{tab:DCF_results_yelp-ngcf}, \ref{tab:DCF_results_yelp-neumf}, and \ref{tab:DCF_results_yelp-lightgcn}.

  \begin{table*}[!htbp]
    \caption{Hyperparameter values of DCF used in the reproducibility experiments.}%
    \label{tab:DCF_hyperparameters}%
    \centering
\small
\begin{adjustbox}{max width=\linewidth}
\begin{tabular}{l|cccccccccccc}
\toprule
Dataset & adressa (GMF) & adressa (LightGCN) & adressa (NGCF) & adressa (NeuMF) & ml-100k (GMF) & ml-100k (LightGCN) & ml-100k (NGCF) & ml-100k (NeuMF) & yelp (GMF) & yelp (LightGCN) & yelp (NGCF) & yelp (NeuMF) \\
Hyperparameter &  &  &  &  &  &  &  &  &  &  &  &  \\
\midrule
batch\_size & 1024 & 1024 & 1024 & 1024 & 1024 & 1024 & 1024 & 1024 & 1024 & 1024 & 1024 & 1024 \\
co\_lambda & 0.1 & 0.0001 & 0.0001 & 0.5 & 0 & 0.0001 & 0.0001 & 0 & 0.0001 & 0.0001 & 0.0001 & 0.0001 \\
drop\_rate & 0.2 & 0.2 & 0.2 & 0.2 & 0.2 & 0.2 & 0.2 & 0.2 & 0.2 & 0.2 & 0.2 & 0.2 \\
dropout & 0 & 0.0 & 0.0 & 0 & 0 & 0.0 & 0.0 & 0 & 0.0 & 0.0 & 0.0 & 0.0 \\
epoch\_decay\_start & 10 & 10 & 10 & 10 & 10 & 10 & 10 & 10 & 10 & 10 & 10 & 10 \\
epochs & 4.0 & 1.0 & 1.0 & 1.0 & 1.0 & 2.0 & 2.0 & 1.0 & 4.0 & [14.0, 13.0, 14.0, 14.0, 13.0] & [14.0, 13.0, 14.0, 14.0, 13.0] & 4.0 \\
eval\_freq & 200 & 2000 & 2000 & 2000 & 200 & 100 & 100 & 200 & 2000 & 2000 & 2000 & 2000 \\
exponent & 1 & 1 & 1 & 1 & 1 & 1 & 1 & 1 & 1 & 1 & 1 & 1 \\
factor\_num & 32 & 32 & 32 & 32 & 32 & 32 & 32 & 32 & 32 & 32 & 32 & 32 \\
learning\_rate & 0.001 & 0.001 & 0.001 & 0.001 & 0.001 & 0.001 & 0.001 & 0.001 & 0.001 & 0.001 & 0.001 & 0.001 \\
num\_gradual & 3500 & 30000 & 30000 & 30000 & 3500 & 30000 & 30000 & 3500 & 30000 & 30000 & 30000 & 30000 \\
num\_layers & 3 & 3 & 3 & 3 & 3 & 3 & 3 & 3 & 3 & 3 & 3 & 3 \\
num\_ng & 1 & 1 & 1 & 1 & 1 & 1 & 1 & 1 & 1 & 1 & 1 & 1 \\
relabel\_ratio & 0.01 & 0.05 & 0.05 & 0.25 & 0.05 & 0.05 & 0.05 & 0 & 0.05 & 0.05 & 0.05 & 0.05 \\
seed & [0, 1, 2, 3, 4] & [0, 1, 2, 3, 4] & [0, 1, 2, 3, 4] & [0, 1, 2, 3, 4] & [0, 1, 2, 3, 4] & [0, 1, 2, 3, 4] & [0, 1, 2, 3, 4] & [0, 1, 2, 3, 4] & [0, 1, 2, 3, 4] & [0, 1, 2, 3, 4] & [0, 1, 2, 3, 4] & [0, 1, 2, 3, 4] \\
time\_step & 3 & 3 & 3 & 3 & 1 & 3 & 3 & 3 & 3 & 3 & 3 & 3 \\
\bottomrule
\end{tabular}

\end{adjustbox}%
  \end{table*}%

\resulttable[adressa-gmf]{tables/DCF/results_adressa_gmf}{DCF}{Adressa}[GMF backbone]

\resulttable[adressa-ngcf]{tables/DCF/results_adressa_ngcf}{DCF}{Adressa}[NGCF backbone]

\resulttable[adressa-neumf]{tables/DCF/results_adressa_neumf}{DCF}{Adressa}[NeuMF backbone]

\resulttable[adressa-lightgcn]{tables/DCF/results_adressa_lightgcn}{DCF}{Adressa}[LightGCN backbone]

\resulttable[ml-100k-gmf]{tables/DCF/results_ml-100k_gmf}{DCF}{ML-100K}[GMF backbone]

\resulttable[ml-100k-ngcf]{tables/DCF/results_ml-100k_ngcf}{DCF}{ML-100K}[NGCF backbone]

\resulttable[ml-100k-neumf]{tables/DCF/results_ml-100k_neumf}{DCF}{ML-100K}[NeuMF backbone]

\resulttable[ml-100k-lightgcn]{tables/DCF/results_ml-100k_lightgcn}{DCF}{ML-100K}[LightGCN backbone]

\FloatBarrier

\resulttable[yelp-gmf]{tables/DCF/results_yelp_gmf}{DCF}{Yelp}[GMF backbone]

\resulttable[yelp-ngcf]{tables/DCF/results_yelp_ngcf}{DCF}{Yelp}[NGCF backbone]

\resulttable[yelp-neumf]{tables/DCF/results_yelp_neumf}{DCF}{Yelp}[NeuMF backbone]

\resulttable[yelp-lightgcn]{tables/DCF/results_yelp_lightgcn}{DCF}{Yelp}[LightGCN backbone]


\end{document}